\documentclass{article}

\usepackage[main, final]{neurips_2026}

\usepackage[utf8]{inputenc} 
\usepackage[T1]{fontenc}    
\usepackage{hyperref}\hypersetup{hidelinks}       
\usepackage{url}            
\usepackage{booktabs}       
\usepackage{amsfonts}       
\usepackage{nicefrac}       
\usepackage{microtype}      
\usepackage{xcolor}         
\usepackage{graphicx}
\usepackage{amsmath}
\usepackage{amssymb}
\usepackage{amsthm}
\usepackage{algorithm}
\usepackage{algpseudocode}
\usepackage{multirow}
\usepackage{subcaption}
\usepackage{tabularx}
\usepackage{array}
\newtheorem{assumption}{Assumption}
\newtheorem{theorem}{Theorem}
\newtheorem{remark}{Remark}
\newtheorem{definition}{Definition}
\newtheorem{proposition}{Proposition}
\newtheorem{lemma}{Lemma}
\newtheorem{corollary}{Corollary}
\newcommand{\Ccal}{\mathcal{C}}
\newcommand{\Dcal}{\mathcal{D}}
\newcommand{\Tcal}{\mathcal{T}}
\newcommand{\Scal}{\mathcal{S}}
\newcommand{\defeq}{\triangleq}
\newcommand{\E}{\mathbb{E}}
\usepackage{wrapfig}
\urldef{\auctioncodeurl}\url{https://github.com/paypal/research/NeurIPS%202026/Specialists-Hold-Generalists-Discount}

\newif\ifcrmarks \crmarkstrue

\title{Specialists Hold, Generalists Discount: Asymmetric Equilibrium in LLM Routing Auctions}

\author{%
  Xinyu Hou \\
  University of Science and Technology of China \\
  Hefei, Anhui \\
  \texttt{houxinyu123@mail.ustc.edu.cn} \\
  \And
  Yang Lu \\
  University of Houston \\
  Houston, TX 77204 \\
  \texttt{ylu17@central.uh.edu} \\
  \And
  Rabimba Karanjai \\
  PayPal AI, PayPal \\
  San Jose, CA  95112 \\
  \texttt{rabimba@gmail.com} \\
  \And
  Pei-Chi Pan \\
  University of Houston \\
  Houston, TX 77204 \\
  \texttt{ppan@cougarnet.uh.edu} \\
  \And
  Sen Lin \\
  University of Houston \\
  Houston, TX 77204 \\
  \texttt{slin50@Central.UH.EDU} \\
  \And
  Lei Xu \\
  Kent State University \\
  Kent, OH 44242 \\
  \texttt{lxu12@kent.edu} \\
  \And
  Weidong Shi \\
  University of Houston \\
  Houston, TX 77204 \\
  \texttt{wshi3@uh.edu} \\
}

\begin{document}
\maketitle
\begin{abstract}
Routing systems for large language models match queries to suppliers on cost--quality grounds, usually taking supplier prices as given. We study the complementary supply-side pricing problem as a sealed-bid first-price reverse auction over collaboration modes. We establish mixed-strategy Bayesian Nash equilibrium (BNE) existence for the finite game and a conditional monotone pure-strategy existence result for continuous games with aggregate own-price monotonicity and continuous payoff aggregates. Cache-based solvers separate routing estimation from equilibrium computation. Experiments use calibrated profiles of nine open-weight LLMs spanning 3B--32B parameters and three task categories. In the tested markets, task leaders tend to retain high own-task bids while weaker substitutes discount; a dominant generalist can weaken this differentiation. Direct audits show that the learned routing caches are not uniformly monotone. We therefore compute mixed profiles by fictitious play and certify them by exhaustive finite-grid unilateral-deviation residuals, rather than invoking the conditional pure-strategy theorem; iterated best response cycles on the audited learned games and serves only as a diagnostic. Analytical-router and finer-grid controls preserve the qualitative price ordering, while cycle periods and supports change. We report monetary consumer surplus, supplier profits, and total welfare separately from the customer's price-weighted utility. The findings characterize the tested routing markets, not a universal pricing law.
\end{abstract}

\section{Introduction}
\label{sec:introduction}
LLMs in production face a substantial price spread: 3–4× across providers serving the same open-weight model and roughly 100× across model classes (as of April 2026; see Appendix ~\ref{app:cost_data} for source data). Routing systems (MasRouter \citep{yue2025masrouter}, RouteLLM \citep{ong2024routellm}, FrugalGPT \citep{chen2023frugalgpt}, and others) exploit this widespread by matching queries to suppliers on cost-quality grounds. Almost all prior routing work optimizes from the \emph{demand} side: given a population of suppliers with fixed prices, how should the router choose? The dual question: given a routing mechanism, how should LLM suppliers \emph{price into} it? has received almost no formal treatment, and supplier incentives feeding into it will shape the eventual welfare properties of the routing infrastructure being built now.

We model supplier-side pricing as a sealed-bid first-price reverse auction (SBFP-RA) layered over a fixed cost--quality routing policy. A selected collaboration mode may use one supplier or several suppliers in different roles. The solver is \emph{cache-compatible}: learned, analytical, or cascade-based routing rules can supply their own allocation tables. This computational interface does not imply that all routers satisfy the hypotheses of our existence results or induce the same equilibrium. Sealed bids represent simultaneous private offers; first-price payment means that each active supplier receives its own quoted payment. The platform implements the customer's routing policy rather than choosing an additional strategic objective.

Our contributions can be summarized as follows. 

(1) We formulate the supply-side pricing game induced by query-dependent cost--quality routing over heterogeneous LLM suppliers.

(2) We establish finite-game mixed BNE existence and conditional continuous-game monotone pure BNE existence. We separate cache construction from equilibrium computation, compute candidate mixed profiles by fictitious play, and certify them by exhaustive unilateral-deviation checks.

(3) We evaluate calibrated markets using nine open-weight LLMs. Task-dependent price ordering survives analytical-router and finer-grid controls in the tested cohorts, although pure versus mixed behavior, supports, and cycle periods depend on the routing rule and grid.

(4) We report welfare in common monetary units, separating consumer surplus and supplier profits from price-weighted customer utility. Reserve factors and alternative tie-breaking are candidate design interventions; their effects require separate evaluation. The code for this work is publicly available.\footnote{\auctioncodeurl}

\vspace{-0.2cm}
\section{Related work}
\label{sec:related}
\vspace{-0.2cm}

\textbf{LLM routing: the demand side.} Recent work trains query-to-supplier routers under cost-quality tradeoffs. MasRouter~\citep{yue2025masrouter} learns a cascaded controller over collaboration modes, roles, and suppliers; RouteLLM~\citep{ong2024routellm} trains routers on human preference data to direct
queries to the cheapest supplier whose quality is acceptable; FrugalGPT~\citep{chen2023frugalgpt} cascades suppliers from cheapest to most expensive; HybridLLM~\citep{ding2024hybridllm} and AutoMix~\citep{aggarwal2024automix} route on predicted query difficulty and self-verification, respectively. 
All take supplier prices as exogenous. \cite{guo2025prillm} studies single-leader Stackelberg pricing; we study the multi-supplier simultaneous reverse auction.

\textbf{Auction theory.} Classical first-price auctions and procurement provide the starting point~\citep{krishna2010auction,mcafeemcmillan1987auctions,milgromweber1982,che1993design,askercantillon2008scoring}. Asymmetric competition has well-established antecedents~\citep{maskinriley2000asymmetric,cantillon2008asymmetries}. We use the single-crossing framework of \citet{athey2001single} under explicit continuity conditions; general discontinuous-game results~\citep{reny1999existence} require additional hypotheses and are not invoked automatically for deterministic routing. Unlike homogeneous-product Bertrand competition, query-dependent capability and collaboration modes allow suppliers to be substitutes on some tasks and complements on others. Unlike Stackelberg pricing, the suppliers here move simultaneously with private costs. The contribution is this calibrated demand structure and its supply-side implications, rather than a new general auction existence theorem. Where the computed equilibria are mixed, quoted prices are dispersed, as in classical models of sales and price dispersion~\citep{varian1980model}; here the dispersion arises from a quality-sensitive allocator rather than from consumer search.

\textbf{Vertical product differentiation.} The asymmetric pattern we find --- specialists holding flat markups while generalists compete on price --- has a natural reading in the industrial-organization literature on vertical product differentiation~\citep{hotelling1929stability, salop1979monopolistic, tirole1988theory, shaked1983natural, mussa1978monopoly}.
The routing-auction setting can thus be read as a particular instantiation of a general phenomenon, with our contribution being the calibration to actual LLM capabilities and the resulting implications for market design.

\textbf{LLMs as economic agents.} A separate line of research studies LLMs as strategic actors in auctions or pricing games~\citep{chen2023aucarena, shah2025synthetic, fish2024algorithmic}. We ask a different question: \emph{they study what LLMs do; we study what LLM markets do}. Our bidders are not prompted language models but supplier organizations setting price functions; the LLM is the priced commodity, not the strategic actor.

\textbf{Research questions.}
We organize the paper around three questions. \textbf{(RQ1)} Does supplier-side pricing under a fixed cost-quality optimizing router admit a Bayesian Nash equilibrium, and what does the equilibrium look like? \textbf{(RQ2)} On real LLM cohorts, when does the predicted asymmetric 
pattern actually arise, and when does it degenerate? \textbf{(RQ3)} How does customer price-sensitivity shape the pattern? Specifically, does intensifying price competition strengthen or weaken specialist rents? Theory (\S\ref{sec:theory}) answers RQ1; calibrated empirics on three trios (\S\ref{sec:calibrated}) answer RQ2; the $\lambda$-sweep (\S\ref{sec:lambda}) answers RQ3.

\section{Model formulation}
\label{sec:model}
 
\noindent\textbf{Multi-agent system design space.}
We formalize the design space of a multi-agent system (MAS) by the finite set of \emph{collaboration modes} $\mathcal{S} = \{S_1, \dots, S_M\}$. Each mode specifies how a group of LLM backbones is composed: a single backbone in \emph{Solo}, sequential composition in \emph{Chain}, or parallel aggregation in \emph{Ensemble}; role-level specifics within a mode are abstracted as in~\cite{yue2025masrouter}.

\noindent\textbf{Bayesian game with three parties.}
Application-level examples of role-specialized LLM collaboration include
UniTranslator for code translation
\citep{karanjai2025collaboration} and HPCAgentTester for HPC unit-test
generation \citep{karanjai2025hpcagenttester}. These motivate the
collaboration abstraction; we do not model their full adaptive workflows. We model the pricing interaction as a Bayesian game with $n$ strategic LLM providers ($i \in N = \{1, \dots, n\}$), a customer, and a non-strategic platform implementing the routing policy. Provider $i$ has a privately known cost $c_i \in \Ccal = [c_{\min}, c_{\max}]$ drawn i.i.d.\ across providers from a common-knowledge prior $F$. The customer submits queries from a distribution $\Dcal$ over a finite set of types $\Tcal = \{\tau_1, \dots, \tau_K\}$ with public reward $r > 0$ and price sensitivity $\lambda > 0$. Provider $i$ chooses a \textbf{per-type discount vector} $\mathbf{d}_i = (d_i^{\tau})_{\tau \in \Tcal} \in D^K$ where $D = [d_{\min}, d_{\max}]$ with $0 < d_{\min} \leq d_{\max} < \infty$. A pure strategy is $\sigma_i : \Ccal \to D^K$. The \textbf{base fee} in mode $S$ is
\begin{equation}
    F_i(S) := \rho_i \cdot \mathrm{tok}_i(S),
    \quad \mathrm{tok}_i(S) := m_i(S) \cdot T_i,
    \label{eq:fee}
\end{equation}
where $m_i(S) \geq 0$ is the token multiplier ($=0$ if $i$ is inactive in $S$), $T_i$ the base token count, $\rho_i$ the public per-token price; the actual payment to provider $i$ for a type-$\tau$ query under mode $S$ is $d_i^{\tau} \cdot F_i(S)$.

\noindent\textbf{Timing and information.}
Stage (i): each provider $i$ observes $c_i \sim F$ privately and commits to $\sigma_i$, producing $\mathbf{d}_i = \sigma_i(c_i)$. (ii) A query $Q$ is drawn, of type $\tau = \mathrm{type}(Q)$. (iii) The customer observes $\mathbf{d} = (\mathbf{d}_1, \dots, \mathbf{d}_n)$ and $Q$, then selects mode $S \in \Scal$ via the routing policy $\pi^*$. Providers commit \emph{before} observing the query; the customer acts after observing both bids and the query.

\noindent\textbf{Customer utility and routing policy.}
For a mode $S$ on query $Q$, let $\alpha(Q, S) \triangleq \Pr(\text{correct} \mid Q, S)$. The customer's expected utility under routing policy $\pi$ is
\begin{equation}
\label{eq:Ucust}
    U_{\mathrm{cust}}(\pi; \mathbf{d})
    = \mathbb{E}_{Q \sim \mathcal{D}} \, \mathbb{E}_{S \sim \pi(\cdot \mid Q, \mathbf{d})}
    \biggl[ r \cdot \alpha(Q, S) - \lambda \sum_{i=1}^{n} d_i^{\mathrm{type}(Q)} F_i(S) \biggr],
\end{equation}

and an ideal optimal policy satisfies $\pi^*(\mathbf{d})\in\operatorname*{arg\,max}_{\pi}U_{\mathrm{cust}}(\pi;\mathbf{d})$. We also use $\pi^*$ to denote a fixed implemented policy, including the learned approximation in the experiments; exact optimality is not assumed for its cache. For the analytical control, ties between maximizing modes are broken lexicographically. Such ties need not be negligible under induced bid distributions, and continuity of the optimal value does not imply continuity of the selected allocation.

The cache interface accommodates different fixed routing policies. The continuous-game pure-strategy result additionally requires aggregate own-price monotonicity and payoff continuity, stated in Section~\ref{sec:theory}. Neither property follows solely from training a policy to optimize Equation~\eqref{eq:Ucust}. Learned finite games are assessed directly using their cached payoffs.

\noindent\textbf{Provider utility and equilibrium.}
Provider $i$'s interim expected utility against opponents' strategies $\sigma_{-i}$ is
\begin{equation}
\label{eq:Ui}
    U_i(\mathbf{d}_i, \sigma_{-i}; c_i)
    = \E_{c_{-i} \sim F^{n-1}} \, \E_{\tau \sim \mathcal{D}} \, \E_{S \sim \pi^*(\cdot \mid \tau, \mathbf{d})}
      \bigl[ d_i^{\tau} F_i(S) - c_i \mathrm{tok}_i(S) \bigr],
\end{equation}

where $\mathbf{d}=(\mathbf{d}_i,\sigma_{-i}(c_{-i}))$. The routing rule observes bids and query information but not hidden costs. In addition, the type-$\tau$ policy depends only on the type-$\tau$ bids; this explicit type-locality assumption justifies the cache and utility decomposition. A BNE satisfies $U_i(\sigma_i^*(c_i),\sigma_{-i}^*;c_i)\ge U_i(\mathbf{d}'_i,\sigma_{-i}^*;c_i)$ for every supplier, almost every cost, and every feasible deviation.

\section{Theoretical results}
\label{sec:theory}
This section separates three statements. The finite Bayesian game always admits a mixed BNE. Continuous-game existence requires additional continuity assumptions. Aggregate own-price monotonicity then yields increasing differences and, under those additional conditions, a monotone pure BNE. These statements do not guarantee convergence of iterated best response or prove the empirical specialist--generalist ordering.

\textbf{(Existence of mixed-strategy BNE).}
We begin with the discrete formulation, in which both the type space and action space are finite grids; this is the formulation solved numerically in Section~\ref{sec:computation}.

\begin{theorem}[Existence in the Discretized Game]
\label{thm:mixed_discrete}
Consider the discretized game $\Gamma_d$ in which the type space is replaced by a finite grid $\mathcal{C}_d = \{c^{(1)}, \dots, c^{(L)}\} \subset \mathcal{C}$ with prior given by a probability vector $(F_\ell)_{\ell=1}^L$, and the action space is replaced by a finite grid $D_d^K$ with $D_d = \{d^{(1)}, \dots, d^{(J)}\} \subset D$. Then $\Gamma_d$ admits at least one mixed-strategy BNE.
\end{theorem}

Theorem~\ref{thm:mixed_discrete} concerns the finite game, not convergence of a particular solver. For continuous actions we state explicit sufficient conditions for existence; the mixed result is given in Appendix~\ref{app:thm_continuous}. The pure result below adds aggregate allocation monotonicity.
 
\textbf{(Type decomposition and existence of monotone pure-strategy BNE).}
We first make the following assumptions:
\begin{assumption}[Regularity]
\label{ass:regularity}
(C1) The type space $\mathcal{C} = [c_{\min}, c_{\max}]$ and the action space $D^K = [d_{\min}, d_{\max}]^K$ are nonempty compact intervals with $0 < d_{\min} \leq d_{\max} < \infty$; (C2) the prior $F$ admits a continuous density $f$ on $\mathcal{C}$ bounded above and below by positive constants; (C3) for each $\tau \in \mathcal{T}$ and $S \in \mathcal{S}$, the accuracy $\alpha(\cdot, S)$ and token consumption $\mathrm{tok}_i(S)$ are well-defined and bounded; (C4) the base fees $F_i(S)$ are bounded uniformly in $i, S$.
\end{assumption}

\begin{assumption}[Aggregate Own-Price Monotonicity]
\label{ass:monotone_customer}
For each supplier $i$ and query type $\tau$, define the expected billable token allocation
\begin{equation}
\label{eq:aggregate_token_allocation}
X_i^\tau(\mathbf{d}) := \sum_{S\in\Scal}\pi^*(S\mid\tau,\mathbf{d})\,\mathrm{tok}_i(S).
\end{equation}
Holding every other bid component fixed, $X_i^\tau$ is non-increasing in $d_i^\tau$.
\end{assumption}

Assumption~\ref{ass:monotone_customer} concerns aggregate expected tokens, not each individual mode probability. The mode-wise condition is stronger: it implies aggregate monotonicity because token quantities are non-negative. The converse need not hold, since traffic can move between modes involving the same supplier. For positive public token prices, exact maximization of the stated linear-payment objective implies aggregate token monotonicity, but not mode-wise monotonicity (Remark~\ref{rem:masrouter_monotone} in Appendix~\ref{app:scc_full}). Approximate learned optimization does not guarantee the aggregate condition. The learned caches do not satisfy the aggregate condition at every grid comparison: expected billable tokens increase after an own-price increase in $33.27\%$ of 3,024 adjacent comparisons. We do not attribute these aggregate violations separately to router-training variation or policy structure. The numerical profiles are therefore certified directly by finite-grid deviations (Section~\ref{sec:computation}; Appendix~\ref{app:revision_audits}), and Theorem~\ref{thm:pure} is not used for them.
 
A defining feature of our model is that a provider's utility decomposes additively across query types, which allows us to apply one-dimensional results from \cite{athey2001single} to the multi-dimensional game.
 
\begin{lemma}[Additive Separability]
\label{lem:separability}
Provider $i$'s interim expected utility decomposes as
\begin{equation}
\label{eq:separability}
    U_i(\mathbf{d}_i, \sigma_{-i}; c_i) = \sum_{\tau \in \Tcal} \Pr_{\Dcal_{\tau}}(\tau) \cdot U_i^\tau(d_i^\tau, \sigma_{-i}^\tau; c_i),
\end{equation}
where $U_i^\tau(d, \sigma_{-i}^\tau; c) = \Phi_i^\tau(d, c)$ depends on the strategies only through their type-$\tau$ components.
\end{lemma}

\begin{theorem}[Conditional Monotone Pure-Strategy BNE]
\label{thm:pure}
Under Assumptions~\ref{ass:regularity} and~\ref{ass:monotone_customer}, suppose additionally that, for every $i,\tau$, both $X_i^\tau(\mathbf{d})$ and
\[
R_i^\tau(\mathbf{d}) := d_i^\tau\sum_{S\in\Scal}\pi^*(S\mid\tau,\mathbf{d})F_i(S)
\]
are jointly continuous in the type-$\tau$ bid profile. Under the independent private-cost specification, the continuous-action game admits a pure BNE with each $\sigma_i^{\tau*}(c_i)$ non-decreasing in $c_i$. Best-response conditions hold for almost every cost type.
\end{theorem}
 
Additive separability reduces the game to scalar-action Bayesian subgames. Within each subgame, aggregate own-price monotonicity implies increasing differences between a supplier's bid and private cost type. Together with payoff continuity and the remaining standing assumptions, this allows us to apply the existence result of \citet{athey2001single}, yielding a monotone pure-strategy equilibrium for each query type. These per-type equilibria can then be combined into an equilibrium of the original game; see Appendix~\ref{app:proof_thm3}. Deterministic mode switches can violate continuity, and finite-grid audits do not establish continuous-domain hypotheses. Theorem~\ref{thm:pure} is not used as a certificate for the learned profiles.

\textbf{(Economic implications).} 

We distinguish cost monotonicity, which follows under the theorem's conditions, from cross-task pricing comparisons, which require additional payoff ordering.

\begin{corollary}[Effective Price Monotonicity]
\label{cor:price_mono}
In the equilibrium of Theorem~\ref{thm:pure}, the per-token quote $\rho_i\sigma_i^{\tau*}(c_i)$ is non-decreasing in $c_i$. For any fixed mode $S$, the payment $F_i(S)\sigma_i^{\tau*}(c_i)$ is also non-decreasing. This does not order expected payments when the selected mode changes.
\end{corollary}

Corollary~\ref{cor:price_mono} recovers the familiar conditional prediction that higher private costs support weakly higher quotes. It does not state that all learned-grid profiles satisfy the theorem's assumptions.

\begin{corollary}[Conditional Cross-Task Pricing]
\label{cor:domain_pricing}
Fix a supplier, a cost, and opponents' strategies. Let $v_H(d)$ and $v_L(d)$ be its interim payoffs on two query types. If both are continuous on $D$ and $v_H(d)-v_L(d)$ is non-decreasing in $d$, then the largest payoff-maximizing bid on type $H$ is no smaller than the largest payoff-maximizing bid on type $L$.
\end{corollary}

This sufficient condition formalizes one way cross-task bid ordering can arise. Capability advantage or lower demand sensitivity alone does not establish the required payoff ordering. The specialist--generalist pattern in Section~\ref{sec:empirical} is an observation in the tested markets, not an unconditional consequence of the existence theorem.

\section{Computational method}
\label{sec:computation}

Training is confined to constructing a fixed routing cache on finite cost and bid grids; two solvers then operate on the cached game by arithmetic. Iterated best response (IBR) is used as a diagnostic, whereas fictitious play (FP) produces the reported mixed profiles, each certified by exhaustive enumeration of unilateral grid deviations. Theorem~\ref{thm:mixed_discrete} guarantees that an exact mixed BNE of each finite game exists; the certificate bounds every supplier--cost type's gain from a unilateral grid deviation from the reported profile.

\textbf{(Discretization).} 
We discretize the cost interval $\mathcal{C} = [c_{\min}, c_{\max}]$ on a uniform grid $\mathcal{C}_d = \{c^{(1)}, \dots, c^{(L)}\}$ with $L$ points and the discount interval $D = [d_{\min}, d_{\max}]$ on a finite grid $D_d = \{d^{(1)}, \dots, d^{(J)}\}$. A pure strategy in the discretized game is a map $\sigma_i: \mathcal{C}_d \to D_d^K$, identified with an array of $L$ vectors of length $K$. Throughout, we take $L = 5$ cost points and $J = 4$ discount levels per type ($D_d = \{0.8, 0.9, 1.0, 1.1\}$); a grid control uses the seven levels $\{0.8, 0.85, \dots, 1.1\}$. With $K=3$ query types, each supplier chooses among $J^K = 4^3 = 64$ discount vectors at each cost point ($7^3=343$ on the seven-point grid).

\textbf{(Customer policy cache).}
The most expensive primitive is the customer's optimal routing policy $\pi^*(\cdot \mid \tau, \mathbf{d})$. Any concrete instantiation of $\pi^*$ , a learned policy trained to optimize (\ref{eq:Ucust}), a cascade-based selection rule, or an analytical decision rule, can be queried at the discrete grid points and stored. We adopt this approach: rather than recomputing $\pi^*$ inside the equilibrium loop, we pre-compute it once on the discretized type$\times$action grid (Appendix~\ref{app:algorithm} describes the specific instantiation used in our experiments). The separation property in Section~\ref{sec:model} implies $\pi^*$ depends on $\mathbf{d}$ only through the type-conditioned components $(d_1^\tau, \dots, d_n^\tau)_{\tau \in \mathcal{T}}$, not on private costs, which makes a one-time pre-computation tractable: a cache $\mathcal{Z}[\tau, d_1, \dots, d_n] \in \Delta(\Scal)$ holding the customer's mode distribution at each $(\tau, d_1, \dots, d_n) \in \Tcal \times D_d^n$, with $K \cdot J^n$ entries total. Once $\mathcal{Z}$ is constructed, every quantity needed by best-response iteration is computable in $O(|\Scal|)$ arithmetic time per query (Proposition~\ref{prop:cache} and proof in Appendix~\ref{app:algorithm}). With two providers and three types $\mathcal{Z}$ has $3 \cdot 16 = 48$ entries; in the three-provider calibrated games, $3 \cdot 64 = 192$ on the four-point grid and $3 \cdot 7^3 = 1{,}029$ on the seven-point grid. Each entry requires one $\pi^*$ evaluation ($\sim$40--60s on a single GPU when the policy is learned), totalling $\sim$30 minutes for the two-provider game and 2--3 hours for the three-provider game on the four-point grid; the cache is computed once and reused across cost grids, priors, and robustness sweeps.

\textbf{(Iterated best response as a diagnostic).}
IBR (Algorithm~\ref{alg:bne} in Appendix~\ref{app:algorithm}) carries out one round per provider, enumerates candidate $\mathbf{d} \in D_d^K$ at each cost point, and selects the per-cost best response against the cache; a sweep costs $O(nLJ^KL^{n-1}K|\Scal|)$ operations, well under one second for two providers. A fixed point verified against every grid deviation is a pure BNE of the finite game. IBR is a pure best-response dynamic: it can stop only at a pure profile, so it must cycle whenever it does not reach a pure equilibrium, in particular when the finite game's equilibria are mixed. A cycle alone therefore neither proves a mixed equilibrium nor rules out pure equilibria elsewhere. IBR cycles on the learned T1--T3 games (periods $(10,2,3)$ on the four-point grid) but reaches pure fixed points under the analytical control.

\textbf{(Fictitious play: reported profiles).}
FP~\citep{brown1951fictitious} treats each supplier--cost pair as an agent. In each round, each agent in turn best-responds to the rivals' current empirical mixtures, taking expectations over rivals' costs and over their past best responses; its reported strategy is the empirical frequency of its own past best responses (Algorithm~\ref{alg:fp} in Appendix~\ref{app:algorithm}). The "Mix" profiles in Table~1 are these FP outputs. FP converges for special classes such as two-player zero-sum games~\citep{robinson1951iterative} but can cycle in general~\citep{shapley1964topics}. We therefore use FP only to find a candidate and rely on the certificate below, never on FP convergence.

\textbf{(Certification).}
For a cost-conditional mixed profile $\mu$, the deviation gain $g_i(c;\mu)$ is the payoff of supplier $i$'s best grid deviation at cost $c$ minus its expected payoff under $\mu$, computed against the product of the rivals' cost-conditional mixtures (Appendix~\ref{app:deviation_audit}). We report $\epsilon(\mu)=\max_{i,c}g_i(c;\mu)$ in supplier-utility units; $\epsilon=0$ is an exact finite-game BNE. By Lemma~\ref{lem:separability}, the maximization splits into $K$ scalar searches. The certificate is relative to the cached finite game: it bounds neither discretization nor routing-estimation error.

Given a cache, initialization, update schedule, and tie-breaking rule, the IBR computation is deterministic. This is cache compatibility, not invariance to the router: changing the routing rule changes the induced game. The analytical control preserves qualitative comparative-advantage pricing, but its pure fixed points differ from the learned games' cycles (Appendix~\ref{app:rational_baseline}).

\section{Empirical findings}
\label{sec:empirical}
 
We now study numerical pricing behavior in synthetic and calibrated finite games. The continuous pure-existence theorem is conditional and is not an empirical certificate. We present the strategy figures as descriptive snapshots of the IBR dynamics and distinguish them from audited mixed profiles reporting their provenance. The main qualitative question is which suppliers retain high task-specific bids, not whether every solver trace converges to a pure equilibrium.

\subsection{Synthetic warmup: the asymmetric pattern in its simplest form}
\label{sec:headline}

\begin{figure}[t]
    \centering
    \includegraphics[width=0.8\columnwidth]{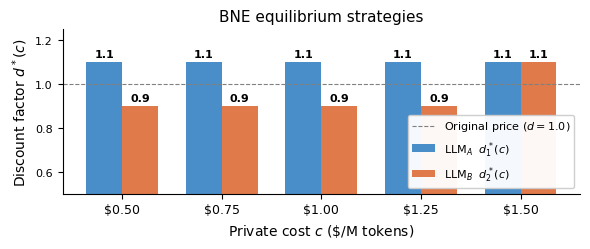}
    \caption{2-LLM uniform-discount strategies (synthetic). Provider A holds at $d=1.1$; B's bid is weakly increasing in its cost.}
    \label{fig:headline}
\end{figure}

The synthetic two-provider example uses one discount factor per supplier, $r=1$, $\lambda=35$, $\rho_i=10^{-5}$ USD/token, $D_d=\{0.8,0.9,1.0,1.1\}$, and costs in $[2,6]\times10^{-6}$ USD/token (profiles in Appendix~\ref{app:synthetic}). Figure~\ref{fig:headline} illustrates the resulting pricing pattern: A holds at the upper bound, while B bids $0.9$ at the four lower cost points and $1.1$ at the highest, so its bid is weakly increasing in cost, consistent with the direction of Corollary~\ref{cor:price_mono}. This descriptive example is separate from the calibrated audits and does not verify the hypotheses of the continuous theorem; cost ordering on the calibrated caches is tested directly in Appendix~\ref{app:revision_audits}.

\subsection{Calibrated three-trio result}
\label{sec:calibrated}

\begin{figure}[htbp]
    \centering
    \includegraphics[width=0.8\columnwidth]{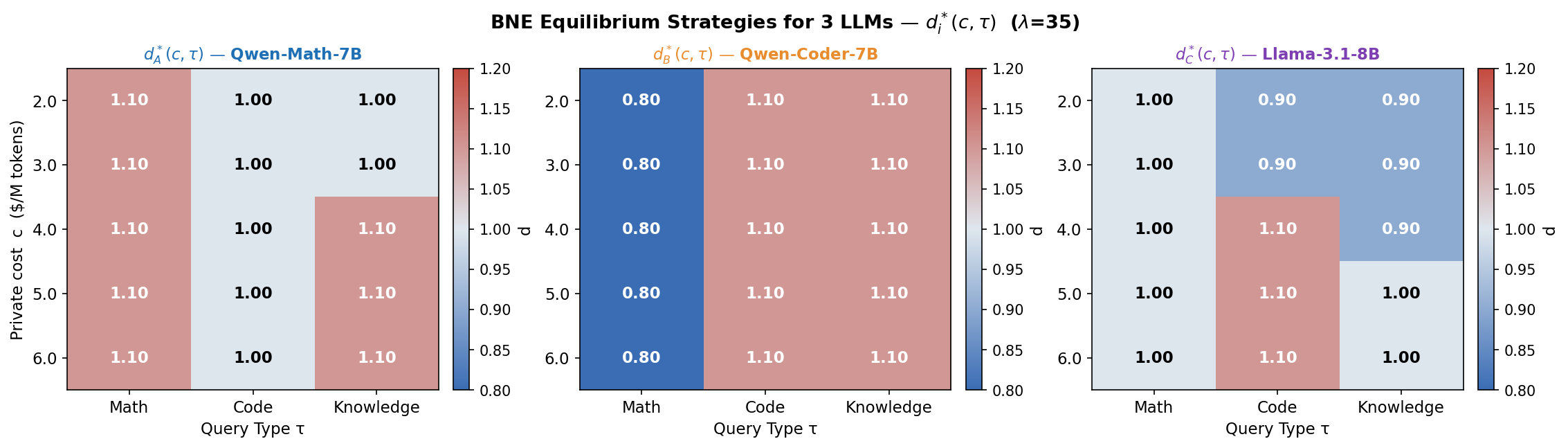}
    \vspace{-0.2em}
    
    \includegraphics[width=0.8\columnwidth]{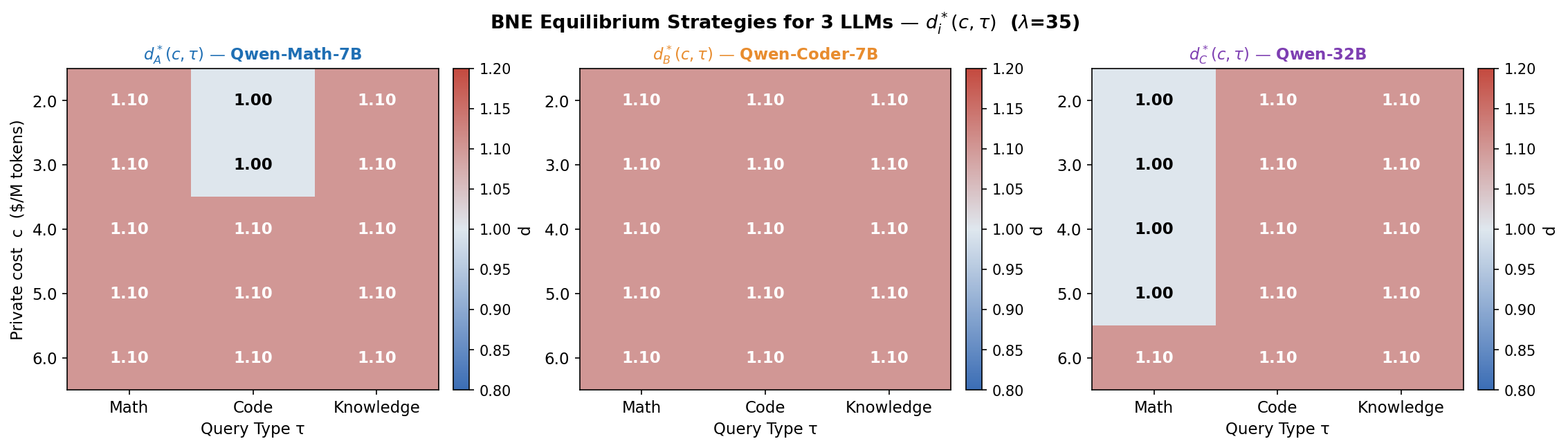}
    \vspace{-0.2em}
    
    \includegraphics[width=0.8\columnwidth]{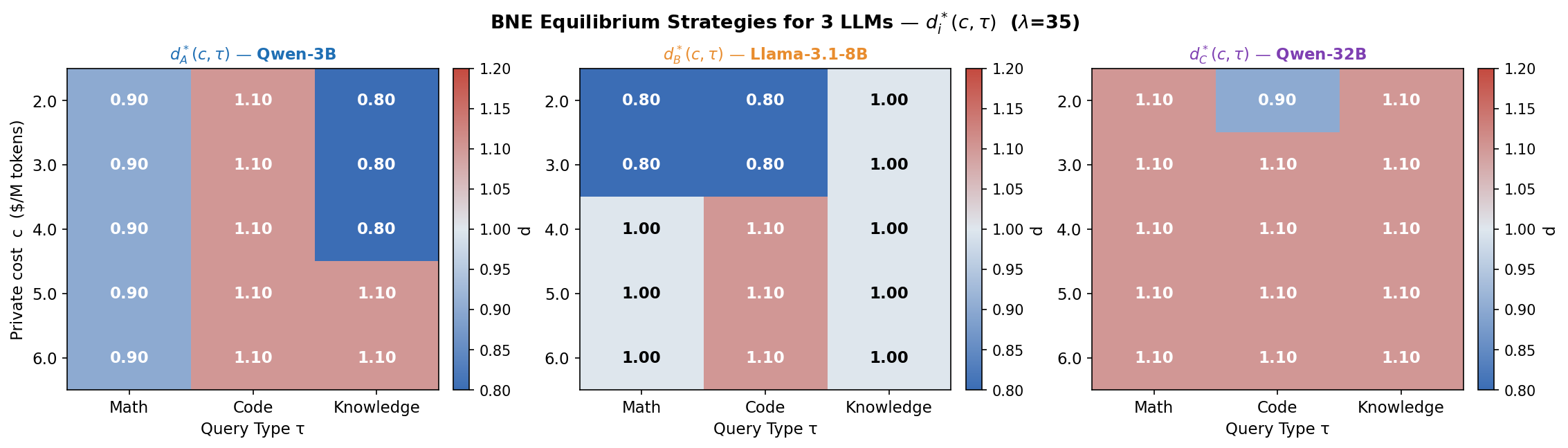}
    \caption{Calibrated IBR strategy snapshots on the four-point grid at $\lambda=35$: T1 (top), T2 (middle), and T3 (bottom). These are IBR snapshots from one phase of each cycle that illustrate task-dependent bid patterns; they are not the FP-certified mixed profiles reported in Table~\ref{tab:welfare_trios}.}
    \label{fig:cal_trios}
\end{figure}
\textbf{Calibration setup.}
The results above establish the asymmetric pattern under stylized capability profiles. We now ask whether it survives the move from stylized to measured.

We calibrate nine open-weight models spanning five families and 3B--32B parameters using GSM8K, MATH, HumanEval, MBPP, and MMLU, grouped into Math, Code, and Knowledge. Parameters include base accuracy, difficulty decay, chain boost, and public-price-based token costs (Appendix~\ref{app:calibration}; Table~\ref{tab:cohort} lists which models enter which cohort). StarCoder2-7B and Mistral-Small-24B-Instruct exhibit anomalous calibration outcomes, and Gemma-2-9B scores zero on HumanEval in every bin. Three benchmark/difficulty cells (MBPP-easy, MBPP-hard, MATH-medium) read zero for every model; the two that enter the abilities (MBPP-easy, MATH-medium) enter as zeros, uniformly across models. The headline T1--T3 cohorts contain none of the three anomalous models; raw calibration entries are retained for transparency, not used to establish their intrinsic capabilities.

\textbf{Three trios and headline result.}

We study T1 (Qwen-Math-7B, Qwen-Coder-7B, Llama-3.1-8B), T2 (Qwen-Math-7B, Qwen-Coder-7B, Qwen-32B), and T3 (Qwen-3B, Llama-3.1-8B, Qwen-32B), at $\lambda=35$. The four-point IBR snapshots in Figure~\ref{fig:cal_trios} illustrate leaders retaining high own-task bids and weaker suppliers discounting. Under IBR, the learned T1--T3 games exhibit cycles with periods $(10,2,3)$ on the four-point grid. Table~\ref{tab:welfare_trios} reports mixed profiles computed by FP on the same cached payoff tables and certified by deviation enumeration (Section~\ref{sec:computation}). The IBR snapshots are therefore interpreted as descriptive solver diagnostics rather than certified equilibrium profiles.

\begin{figure}[htbp]
    \centering
    \includegraphics[width=0.8\columnwidth]{figures/S1_specialist_lambda35.png}
    \vspace{-0.3em}
    
    \includegraphics[width=0.8\columnwidth]{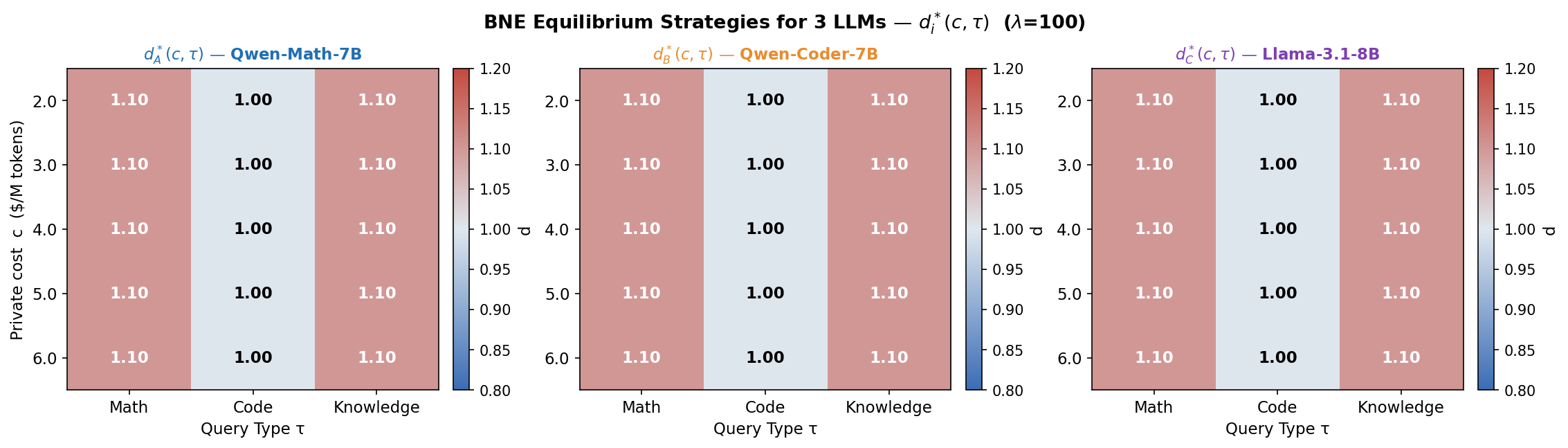}
    \vspace{-0.3em}
    
    \includegraphics[width=0.8\columnwidth]{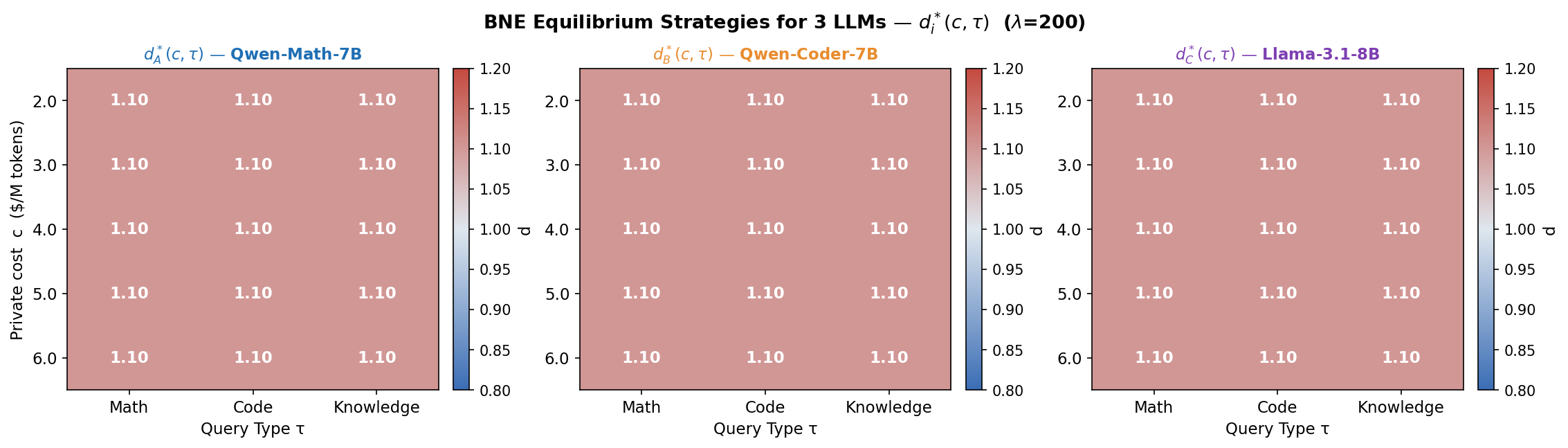}
    \vspace{-0.3em}
    
    \includegraphics[width=0.8\columnwidth]{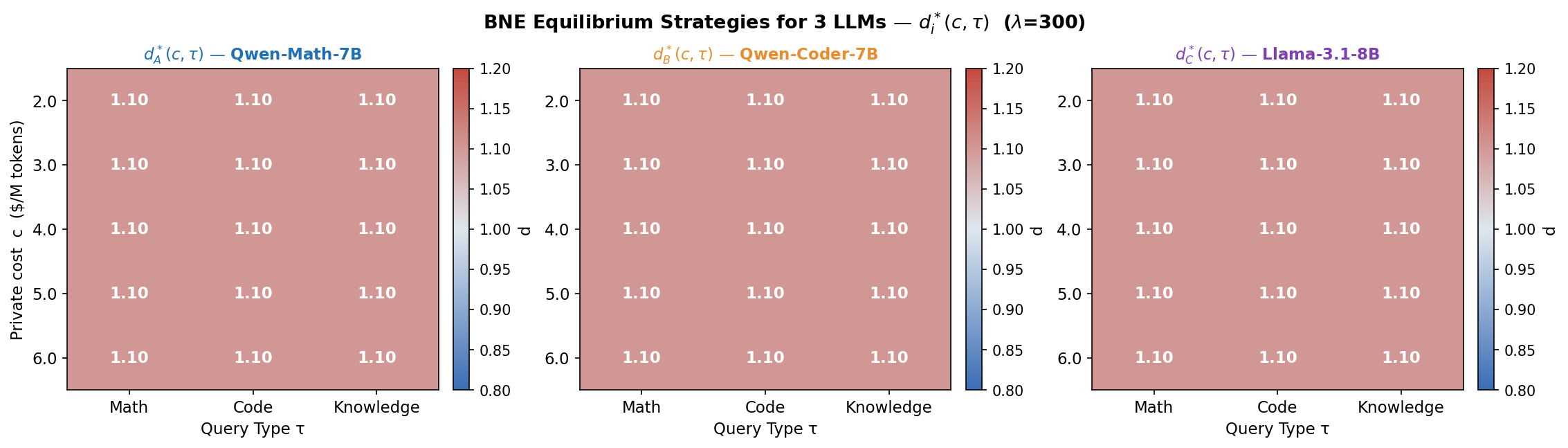}
    \caption{IBR solver outputs for T1 as $\lambda$ varies (top to bottom: $\lambda=35,100,200,300$). Task differentiation weakens as $\lambda$ increases. The $\lambda=35$ and $\lambda=100$ panels are non-converged snapshots, whereas the $\lambda=200$ and $\lambda=300$ runs reach uniform upper-bound fixed points.}
    \label{fig:cal_lambda}
\end{figure}
\textbf{Cohort contrast in the IBR snapshots.}

The T2 snapshot has 39 of 45 displayed bid cells at $d_{\max}$, whereas T1 and T3 show stronger task-dependent differentiation. These observations motivate a comparative-advantage interpretation: a dominant generalist can absorb demand redirected by competitors' discounts. The analytical and finer-grid controls preserve the qualitative ordering, but not the same support or pure/mixed classification. 

\begin{table}[t]
\centering
\small
\caption{Absolute welfare per query in the model's common monetary units, rounded to six decimals. ``Mix'' denotes the mixed profile computed by FP and certified by deviation enumeration ($\epsilon=7.44\times10^{-6}$, $4.67\times10^{-7}$, and $3.08\times10^{-7}$ for T1--T3), rather than an IBR snapshot or cycle average. $U_{\mathrm{cust}}$ is reported separately because its payment weight is $\lambda=35$. Supplier-level profits and planner values appear in Table~\ref{tab:absolute_welfare_audit}.}
\label{tab:welfare_trios}
\begin{tabular}{llrrrr}
\toprule
Trio & Profile & $CS_{\mathrm{mon}}$ & $\sum_i PS_i$ & $W_{\mathrm{mon}}$ & $U_{\mathrm{cust}}$\\
\midrule
T1 & No discount & .588878 & .007501 & .596379 & .163829\\
   & Mix & .603248 & .008141 & .611389 & .151522\\
T2 & No discount & .640743 & .007098 & .647841 & .238522\\
   & Mix & .662589 & .008266 & .670855 & .215091\\
T3 & No discount & .638612 & .007740 & .646352 & .200033\\
   & Mix & .642173 & .007999 & .650172 & .195297\\
\bottomrule
\end{tabular}
\end{table}

\paragraph{Cycling and numerical equilibrium quality.}
IBR cycling is a solver diagnostic and does not by itself characterize the market's equilibrium structure: it occurs in T1--T3 as well as in the follow-up cohorts T5--T8 (Appendix~\ref{app:cycling_regime}). Averaging over a cycle produces a candidate distribution, not a proof of equilibrium. Evaluated by deviation enumeration, the T5--T8 cycle averages have residuals $9.77\times10^{-5}$, $9.92\times10^{-5}$, $1.10\times10^{-4}$, and $9.68\times10^{-5}$, respectively; the evaluated T8 cycle has period 4. Across six independently estimated payoff caches---one cache for each of T1 and T7 at seeds 7, 11, and 42---IBR cycle averages have residuals $6.31\times10^{-5}$--$2.48\times10^{-4}$, whereas FP reaches $4.47\times10^{-7}$--$3.53\times10^{-5}$. Differences among solver traces alone do not demonstrate multiple equilibria or distinct equilibrium basins.

\subsection{Counterintuitive sensitivity to customer price-sensitivity}
\label{sec:lambda}

The T1 $\lambda$ sweep (Figure~\ref{fig:cal_lambda}) shows weaker task differentiation as the customer places more weight on price, approaching uniform upper-bound bids in the displayed high-$\lambda$ runs. This is an observed sensitivity of this calibration, not a universal comparative-static theorem. Changing $\lambda$ changes routing thresholds and therefore the supplier's quantity response. It does not directly multiply supplier payments or supplier profit in Equation~\eqref{eq:Ui}. We interpret the plots as consistent with threshold-driven allocation and do not infer a general ``margin loss scales with $\lambda$'' mechanism.

\textbf{Synthesis.} Synthetic examples illustrate heterogeneous bid incentives. Calibrated audits add finite-grid deviation residuals, absolute welfare accounting, and controls for routing rules, grid resolution, and cache seeds. They support task-dependent comparative-advantage pricing in the tested markets, while revealing router-dependent equilibrium structure and non-uniform learned-cache monotonicity.

\subsection{Robustness}
\label{sec:robustness}

\begin{figure}[ht]
\centering
\vspace{-0.4cm}
\includegraphics[width=1\textwidth]{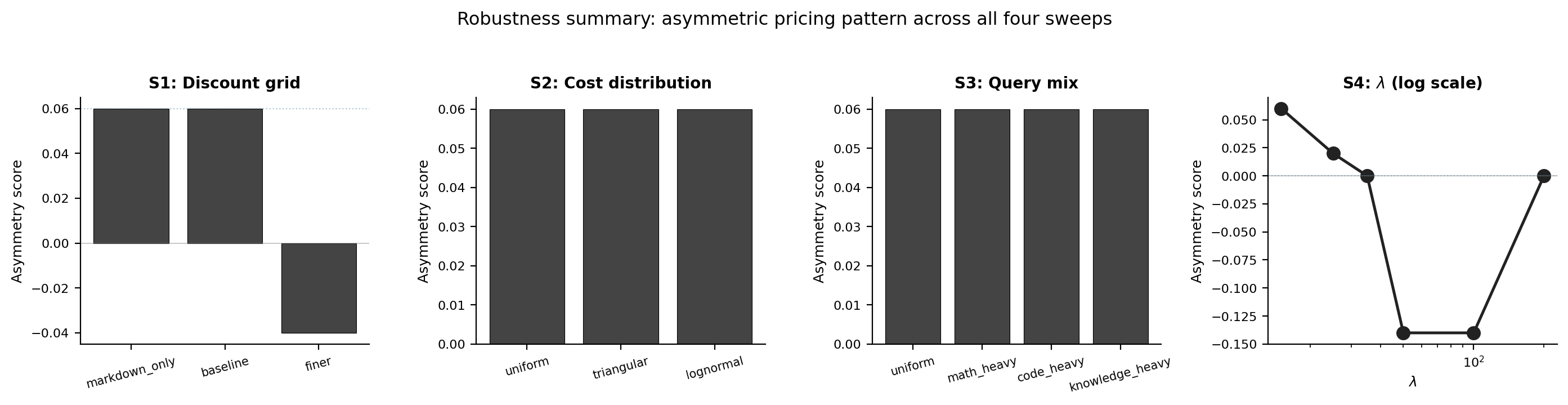}
\caption{Summary of the four robustness sweeps. The asymmetry score (\ref{eq:asym_score}) is positive in every configuration tested.}
\label{fig:robust_summary}
\vspace{-0.5cm}
\end{figure}

We report two complementary robustness analyses: synthetic parameter sweeps and calibrated controls. The synthetic sweeps vary the bid grid, cost prior, query mix, and $\lambda$ and summarize task differentiation using
\begin{equation}
\label{eq:asym_score}
    \mathrm{asym} := \bigl( \bar d_A^{\,\mathrm{Math}} - \bar d_A^{\,\mathrm{Code}} \bigr) + \bigl( \bar d_B^{\,\mathrm{Code}} - \bar d_B^{\,\mathrm{Math}} \bigr),
\end{equation}

where $\bar d_i^\tau$ averages the displayed bids over cost types. Figure~\ref{fig:robust_summary} describes these synthetic runs (Appendix~\ref{app:robustness}). In the calibrated control, on the seven-point grid $\{.8,.85,.9,.95,1,1.05,1.1\}$ with its own cache, learned T1--T3 cycle under IBR with periods $(30,4,4)$, against $(10,2,3)$ on the four-point grid. Certified monetary welfare changes by $-1.19\%$, $-.34\%$, and $-.57\%$. T1 specialists' own-task bids move from $1.10/1.10$ to $1.08/1.10$, while the T2/T3 Knowledge leader remains at $1.10$. Thus qualitative ordering is more stable than support, period, or pure/mixed classification. Appendix~\ref{app:revision_audits} reports the analytical and seed controls.

\section{Welfare and practical implications}
\label{sec:welfare}

We evaluate the allocations induced by the pricing profiles and compare their monetary welfare with a planner benchmark. Price-weighted customer utility and monetary surplus answer different questions and must not be combined without accounting for their units.

Customer utility weights payment by $\lambda$, whereas supplier profit weights it by one. Let expectations include query types, private costs, routing randomization, and any independently mixed bids. In common monetary units per query, define
\begin{align}
CS_{\mathrm{mon}}&:=\E\left[r\alpha(Q,S)-\sum_i d_i^\tau F_i(S)\right],\\
PS_i&:=\E\left[d_i^\tau F_i(S)-c_i\mathrm{tok}_i(S)\right],\\
W_{\mathrm{mon}}&:=CS_{\mathrm{mon}}+\sum_iPS_i
=\E\left[r\alpha(Q,S)-\sum_i c_i\mathrm{tok}_i(S)\right].
\label{eq:welfare_mon}
\end{align}
Here $r\alpha$ is the model's monetized value of correctness, not measured customer willingness to pay. Transfers cancel for a fixed allocation, but bids and $\lambda$ can change that allocation and hence expected monetary welfare. We report $U_{\mathrm{cust}}$ separately; $W_{\mathrm{nat}}:=U_{\mathrm{cust}}+\sum_iPS_i$ is a utility index, not monetary total surplus when $\lambda\ne1$. The planner chooses a mode maximizing $r\alpha(Q,S)-\sum_i c_i\mathrm{tok}_i(S)$ with the same feasible modes and information on realized costs. Its monetary gap defines $\mathrm{DWL}:=W_{\mathrm{mon}}^{\mathrm{SP}}-W_{\mathrm{mon}}^{\mathrm{alloc}}\ge0$. No discount means $d_i^\tau=1$, distinct from the upper-bound initialization $d_{\max}=1.1$.

\textbf{Welfare results and implications.}
The certified FP profiles increase monetary consumer surplus relative to no discount by approximately $2.44\%$, $3.41\%$, and $0.56\%$ in T1--T3, while price-weighted customer utility decreases. These measures answer different questions because $U_{\mathrm{cust}}$ applies the payment weight $\lambda=35$, whereas monetary consumer surplus is expressed in common monetary units. Monetary welfare remains below the planner benchmark (Table~\ref{tab:absolute_welfare_audit}). For T3, the certified FP profile changes $U_{\mathrm{cust}}$ from $0.200033$ to $0.195297$ ($-2.37\%$), while the diagnostic IBR cycle-average profile has $U_{\mathrm{cust}}=0.193561$ and a deviation residual of $4.16\times10^{-5}$. Because these values are evaluated under different strategy profiles, we use the FP-certified value as the reported equilibrium result and retain the IBR cycle average only as a solver diagnostic. Reserve bid factors and alternative tie-breaking remain candidate interventions, not experimentally established remedies.

\section{Conclusion and limitations}
\label{sec:discussion}

We study supply-side pricing induced by heterogeneous LLM routing, with cache-compatible solvers and fictitious-play profiles certified by direct finite-grid deviation audits. The theoretical guarantees distinguish unconditional finite-game mixed existence from conditional continuous-game existence. The tested controls support qualitative comparative-advantage pricing, not universal router invariance, exact mixed BNE from cycling, or a continuous-grid limit. Limitations include one-shot independent private costs, nine calibrated models, three broad task categories, anomalous calibration and grading outcomes, and finite bid and cost grids, with the five-point cost grid held fixed. Latency, capacity constraints, repeated pricing, platform incentives, larger supplier sets, richer task distributions, and evaluated mechanism interventions remain open. Absolute monetary welfare and price-weighted customer utility must be interpreted separately.

\begin{ack}
\par{\textbf{Funding.}  Funding in direct support of this work: the North Atlantic Treaty Organisation under SPS G7200.}

\textbf{Competing interests.} The authors declare no competing interests.
\end{ack}

\bibliographystyle{unsrtnat}
\bibliography{ref}

\appendix
\renewcommand{\thesection}{\Alph{section}}
\setcounter{section}{0}

\section{Theoretical proofs and additional theory}
\label{app:proofs}

This appendix collects the proofs deferred from Section~\ref{sec:theory}, the continuous-game existence result, the formal single-crossing development, and several supporting remarks.

\subsection{Restatement of regularity assumption}

For convenience we restate the regularity assumption used throughout:

\begin{quote}
\textbf{Assumption~\ref{ass:regularity} (Regularity).} The type space $\mathcal{C}$ and action space $D^K$ are nonempty compact intervals; the prior $F$ admits a continuous density bounded above and below by positive constants; the per-mode accuracy and token consumption are well-defined and bounded; and the base fees are uniformly bounded.
\end{quote}

These regularity conditions describe the continuous model. The numerical experiments replace continuous costs by finite probability distributions; a finite-grid audit is not a verification of all continuous-model hypotheses.

\subsection{Proof of Theorem~\ref{thm:mixed_discrete} (mixed-strategy BNE in the discretized game)}
\label{app:proof_thm1}

By the Harsanyi transformation~\citep{harsanyi1967games}, the Bayesian game $\Gamma_d$ is equivalent to a finite strategic-form game $G$ in which each player-type pair $(i, c^{(\ell)})$ is treated as a distinct ``agent.'' The induced game $G$ has $nL$ agents, each with $J^K$ pure actions, and payoffs that are multilinear in the agents' mixed strategies. By Nash's existence theorem~\citep{nash1950equilibrium}, $G$ admits at least one mixed Nash equilibrium. The standard correspondence between equilibria of $G$ and Bayesian equilibria of $\Gamma_d$~\citep{harsanyi1967games} then yields the result. \hfill$\square$

\subsection{Existence in the continuous game}
\label{app:thm_continuous}

The finite-game theorem requires no routing continuity. A sufficient condition for continuous-game mixed existence is stated separately below.

\begin{theorem}[Conditional Existence in the Continuous Game]
\label{thm:mixed_continuous}
Under Assumption~\ref{ass:regularity} and the independent private-cost model, suppose the expected revenue and token allocation aggregates $R_i^\tau$ and $X_i^\tau$ in Theorem~\ref{thm:pure} are jointly continuous in actions for every supplier and query type. Then the continuous game admits a BNE in distributional strategies.
\end{theorem}
\begin{proof}
For realized cost $c_i$, the per-query-type payoff is $R_i^\tau(\mathbf{d})-c_iX_i^\tau(\mathbf{d})$. It is bounded and jointly continuous in actions and $c_i$ on compact domains; a finite query-type sum preserves these properties. In particular, action continuity is uniform in the bounded private costs. The compact metric action and type spaces and independent continuous cost densities satisfy the type-distribution and integrability requirements of the distributional-strategy existence result of \citet{milgrom1985distributional}. That result supplies a BNE in distributional strategies.
\end{proof}
The added continuity is substantive. A deterministic utility-maximizing mode selector can jump at ties; continuity of the customer's optimal value or continuity away from bid-space tie surfaces does not establish continuity of supplier payoffs. Atomless costs do not prevent bid strategies from pooling on a switching surface. We do not apply this result to a discontinuous routing rule without a separate existence argument.

\subsection{Single-crossing condition (full development)}
\label{app:scc_full}

\begin{remark}[Aggregate versus mode-wise monotonicity]
\label{rem:masrouter_monotone}
The weighted sum $X_i^\tau$ is the quantity required by the single-crossing proof. Non-increasing probabilities for all modes involving $i$ imply non-increasing $X_i^\tau$, but reallocation between such modes can violate mode-wise monotonicity without violating the aggregate condition. For the ideal exact optimizer in Equation~\eqref{eq:Ucust}, write the objective with other bids fixed as $A(\pi)-\lambda\rho_i d_i^\tau X_i^\tau(\pi)$, where $A$ is independent of $d_i^\tau$. Optimality of $\pi_H$ at $d_H$ and $\pi_L$ at $d_L$ gives, on adding the two optimality inequalities,
\[
\lambda\rho_i(d_H-d_L)(X_i^\tau(\pi_L)-X_i^\tau(\pi_H))\ge0.
\]
Thus $X_i^\tau(\pi_H)\le X_i^\tau(\pi_L)$ when $d_H>d_L$ and $\lambda\rho_i>0$. For a supplier with $\rho_i=0$, this argument alone gives no token ordering. This exact-optimization result does not imply mode-wise probability monotonicity, action continuity, or the same property for an approximate learned policy. Finite-grid audits in Appendix~\ref{app:revision_audits} concern only tested comparisons.
\end{remark}

\begin{definition}[Single-Crossing Condition, \citealp{athey2001single}]
\label{def:scc}
Fix a player $i$, a query type $\tau \in \Tcal$, and a strategy profile $\sigma_{-i}$ for the opponents. The per-type interim payoff
\begin{equation}
\label{eq:per_type_payoff}
    \Phi_i^\tau(d, c) \defeq \E_{c_{-i} \sim F^{n-1}} \E_{S \sim \pi^*(\cdot \mid \tau, (d, \sigma_{-i}^\tau(c_{-i})))} \bigl[ d \cdot F_i(S) - c \cdot \mathrm{tok}_i(S) \bigr]
\end{equation}
satisfies the \emph{single-crossing condition (SCC) in $(d; c)$} if for every $d_H > d_L$ in $D$ and every $c_H > c_L$ in $\Ccal$,
\begin{equation}
\label{eq:scc}
    \Phi_i^\tau(d_H, c_L) - \Phi_i^\tau(d_L, c_L) \;\geq\; 0
    \;\Longrightarrow\;
    \Phi_i^\tau(d_H, c_H) - \Phi_i^\tau(d_L, c_H) \;\geq\; 0.
\end{equation}

A sufficient condition for the implication above is increasing differences: for every $d_H>d_L$, the incremental return $\Delta\Phi_i^\tau(d_H,d_L;c):=\Phi_i^\tau(d_H,c)-\Phi_i^\tau(d_L,c)$ is non-decreasing in $c$. We establish this stronger property; it is not in general equivalent to the single-crossing implication.
\end{definition}

\begin{proposition}[Single-Crossing Holds]
\label{prop:scc}
Under Assumptions~\ref{ass:regularity} and~\ref{ass:monotone_customer}, the per-type interim payoff $\Phi_i^\tau$ satisfies the single-crossing condition for every player $i$, every query type $\tau$, and every opponent strategy profile $\sigma_{-i}$.
\end{proposition}

\begin{proof}
Fix $i$, $\tau$, $\sigma_{-i}$, and $d_H > d_L$ in $D$. Let $\pi^*_H(S; c_{-i}) \defeq \pi^*(S \mid \tau, (d_H, \sigma_{-i}^\tau(c_{-i})))$ and analogously $\pi^*_L$. Decompose the incremental return:
\begin{align}
\Delta\Phi_i^\tau(d_H, d_L; c)
&= \E_{c_{-i}} \sum_{S \in \Scal} \Bigl[ \pi^*_H(S; c_{-i})\bigl(d_H F_i(S) - c\,\mathrm{tok}_i(S)\bigr) - \pi^*_L(S; c_{-i})\bigl(d_L F_i(S) - c\,\mathrm{tok}_i(S)\bigr) \Bigr] \notag \\[2pt]
&= \underbrace{\E_{c_{-i}} \sum_S \bigl[\pi^*_H(S;c_{-i})\,d_H - \pi^*_L(S;c_{-i})\,d_L\bigr] F_i(S)}_{\text{revenue difference; independent of } c} \notag \\
&\quad - c \cdot \underbrace{\E_{c_{-i}} \sum_S \bigl[\pi^*_H(S;c_{-i}) - \pi^*_L(S;c_{-i})\bigr] \mathrm{tok}_i(S)}_{\defeq \, B}.
\label{eq:scc_decomp}
\end{align}

Let $\mathbf{d}_H(c_{-i})$ and $\mathbf{d}_L(c_{-i})$ denote the bid profiles entering $\pi_H^*$ and $\pi_L^*$; they differ only in $i$'s type-$\tau$ bid. Then
\[
B=\E_{c_{-i}}\left[X_i^\tau(\mathbf{d}_H(c_{-i}))-X_i^\tau(\mathbf{d}_L(c_{-i}))\right]\le0
\]
by aggregate own-price monotonicity, pointwise in $c_{-i}$. The cost prior is independent of $c$, and the routing rule does not observe hidden costs, so $B$ and the revenue difference are independent of $c$. For $c_H>c_L$,
\[
\Delta\Phi_i^\tau(d_H,d_L;c_H)-\Delta\Phi_i^\tau(d_H,d_L;c_L)=-(c_H-c_L)B\ge0.
\]
Thus the payoff has increasing differences in $(d,c)$, which implies Equation~\eqref{eq:scc}. Strictly positive increments also remain positive, so the strong single-crossing requirement used in the monotone-existence argument is met.
\end{proof}

\begin{remark}[Economic Interpretation]
\label{rem:scc_econ}
The economic content of Proposition~\ref{prop:scc} is the classical \emph{volume-versus-margin} trade-off. A low-cost provider ($c$ small) finds the ``volume strategy'' (low $d$, high market share) attractive: each unit served carries a positive margin $d \cdot F_i(S) - c \cdot \mathrm{tok}_i(S)$, and there are many units to serve. A high-cost provider, by contrast, earns a small margin per unit and must rely on the ``margin strategy'' (high $d$, low market share) to remain profitable. The single-crossing condition formalizes the comparative statics: as cost rises, the marginal benefit of charging more, i.e., raising $d$, increases. This is the structural force driving the monotone equilibrium of Theorem~\ref{thm:pure}.
\end{remark}

\subsection{Proof of Lemma~\ref{lem:separability} (Additive separability)}
\label{app:proof_separability}

The implemented type-$\tau$ routing policy is assumed to depend only on the type-$\tau$ bids. This separability is part of the cache construction, not a consequence of hidden-cost independence alone. Each payoff term then involves only the corresponding bid component, and exchanging the finite task-type and mode sums in Equation~\eqref{eq:Ui} yields Equation~\eqref{eq:separability}. \hfill$\square$

\subsection{Full proof of Theorem~\ref{thm:pure} (monotone pure-strategy BNE)}
\label{app:proof_thm3}

The proof proceeds in three steps.

\medskip
\noindent\textbf{Step 1 (Decomposition into type-$\tau$ subgames).}
By Lemma~\ref{lem:separability}, the maximization in $\mathbf{d}_i \in D^K$ separates:
\begin{equation}
\label{eq:argmax_decomp}
    \operatorname*{arg\,max}_{\mathbf{d}_i \in D^K} U_i(\mathbf{d}_i, \sigma_{-i}; c_i)
    =
    \prod_{\tau \in \mathcal{T}}
    \operatorname*{arg\,max}_{d \in D} U_i^\tau(d, \sigma_{-i}^\tau; c_i).
\end{equation}
Hence $\sigma_i^*$ is a best response to $\sigma_{-i}^*$ in the original game $\Gamma$ if and only if, for every $\tau$, the component $\sigma_i^{\tau*}: \Ccal \to D$ is a best response in the one-dimensional subgame $\Gamma^\tau$ in which the action space is $D$ and the payoff function is $U_i^\tau$.

\medskip

\noindent\textbf{Step 2 (Conditional subgame existence).}
Each query-type subgame has compact interval type and action spaces and independent atomless cost densities. Its ex post payoff is $R_i^\tau(\mathbf{d}^\tau)-c_iX_i^\tau(\mathbf{d}^\tau)$, bounded and jointly continuous by the explicit hypotheses of Theorem~\ref{thm:pure}. Proposition~\ref{prop:scc} gives increasing differences against every fixed opponent strategy profile, in particular against non-decreasing strategies. The continuous-payoff monotone pure-equilibrium existence result of \citet{athey2001single} therefore applies, yielding a monotone pure BNE in each subgame, with best-response conditions for almost every cost. This uses joint payoff continuity, not continuity merely away from switching boundaries. It does not invoke the specialized discontinuous-auction Theorem~6 without checking its additional assumptions.

\medskip
\noindent\textbf{Step 3 (Reassembly).}
Define the composite strategy
\begin{equation}
    \sigma_i^*(c_i) \defeq \bigl( \sigma_i^{\tau_1*}(c_i), \dots, \sigma_i^{\tau_K*}(c_i) \bigr) \in D^K, \quad i \in N.
\end{equation}
By Step 1, $\sigma_i^*$ is a best response to $\sigma_{-i}^*$ in $\Gamma$ if and only if each component $\sigma_i^{\tau*}$ is a best response in $\Gamma^\tau$, which holds by Step 2. Therefore $\sigma^* = (\sigma_1^*, \dots, \sigma_n^*)$ is a pure BNE of $\Gamma$. The monotonicity of each component $\sigma_i^{\tau*}$ in $c_i$ is preserved by the assembly. \hfill$\square$

\begin{remark}[Scope of continuous-game existence]
Both continuous-game existence results impose explicit continuity conditions. The pure result also imposes aggregate monotonicity. Neither result certifies the learned finite-game profiles or guarantees convergence of IBR. Deterministic analytical routing requires a separate argument at switching boundaries if continuous-game existence is claimed.
\end{remark}

\subsection{Proof of Corollary~\ref{cor:price_mono}}
\label{app:proof_cor1}

Both $\rho_i$ and the fixed-mode fee $F_i(S)$ are non-negative constants independent of $c_i$. Multiplying a non-decreasing bid by either constant preserves monotonicity. No conclusion about the distribution of selected modes is needed. \hfill$\square$

\subsection{Proof of Corollary~\ref{cor:domain_pricing}}
\label{app:proof_cor2}

\begin{proof}
Let $d_H$ and $d_L$ be the greatest maximizers of $v_H$ and $v_L$, which exist by continuity on compact $D$. Suppose $d_H<d_L$. Optimality yields $v_H(d_H)-v_H(d_L)\ge0$ and $v_L(d_L)-v_L(d_H)\ge0$. Monotonicity of $v_H-v_L$ gives
\[
v_H(d_H)-v_L(d_H)\le v_H(d_L)-v_L(d_L).
\]
The sum of the two non-negative optimality differences is therefore at most zero. Both must be zero, so $d_L$ is also a maximizer of $v_H$, contradicting the choice of $d_H$ as its greatest maximizer. Thus $d_H\ge d_L$.
\end{proof}

\subsection{Reduction to classical FPSBA}
\label{app:fpsba}

\begin{remark}[Classical procurement comparison]
\label{rem:fpsba}
For symmetric risk-neutral procurement bidders with independent uniform costs on $[0,\bar c]$, the textbook unrestricted-bid equilibrium is $b^*(c)=c+(\bar c-c)/n$~\citep{krishna2010auction}. This provides an economic comparison when quality is identical and allocation goes to the lowest quote. It is not a direct corollary of our continuous-payoff theorem: winner-take-all routing is discontinuous at ties, and the bounded multiplier action set need not contain all textbook bids.
\end{remark}
\subsection{Non-uniqueness and equilibrium selection}
\label{sec:uniqueness}

\begin{remark}[Equilibrium selection]
\label{prop:nonunique}
The existence results do not assert uniqueness. If a query-type subgame has several equilibria, separability allows different combinations across types. Symmetric capabilities alone do not establish any particular asymmetric pair as an equilibrium. Likewise, different IBR cycles or snapshot welfare values do not prove multiplicity; each candidate must be evaluated by its own deviation gains.
\end{remark}
\subsection{Iterated best-response equilibrium selection}
\label{app:ibr_selection}

\begin{remark}[Iterated best-response selection]
\label{rem:ibr}
IBR is initialized at $d_{\max}$, an upper-bound quote rather than the $d=1$ no-discount benchmark. Given a fixed cache, schedule, and tie-breaking, the trace is deterministic. A fixed point verified against every grid deviation is a pure BNE of that finite game. A cycle is an algorithmic outcome; neither existence nor non-existence of pure equilibria elsewhere follows. Empirical cycle distributions require a separate deviation audit. The reported profiles are therefore computed by fictitious play and certified by enumeration (Section~\ref{sec:computation}, Appendix~\ref{app:fp}); IBR serves as a diagnostic.
\end{remark}

\section{Computational method, algorithm, and implementation}
\label{app:algorithm}

This appendix collects the details deferred from Section~\ref{sec:computation}: the cache-decomposition proposition and its proof, the IBR pseudocode (Algorithm~\ref{alg:bne}), the fictitious-play pseudocode (Algorithm~\ref{alg:fp}), a remark on IBR cycles, implementation notes, and the analytical-router control.

\subsection{Cache decomposition: formal statement and proof}
\label{app:cache}

We formalize the cache pre-computation summarized in Section~\ref{sec:computation}.

\begin{proposition}[Cache Decomposition]
\label{prop:cache}
For each query type $\tau \in \Tcal$ and each discount tuple $(d_1, \dots, d_n) \in D_d^n$, let
\begin{equation}
\label{eq:cache_entry}
    \mathcal{Z}[\tau, d_1, \dots, d_n] \defeq \bigl( \pi^*(S \mid \tau, \mathbf{d}) \bigr)_{S \in \Scal} \in \Delta(\Scal)
\end{equation}
denote the customer's optimal mode distribution under any discount profile $\mathbf{d}$ whose type-$\tau$ components are $(d_1, \dots, d_n)$. The full cache $\mathcal{Z}$ contains $K \cdot J^n$ entries; once $\mathcal{Z}$ is constructed, every quantity needed by the best-response iteration (provider utilities, customer utility, mode-selection frequencies) is computable in $O(|\Scal|)$ arithmetic time per query.
\end{proposition}

\begin{proof}
By the separation property in Section~\ref{sec:model}, the customer's optimization for type $\tau$ depends on $\mathbf{d}$ only through its type-$\tau$ components $(d_1^\tau, \dots, d_n^\tau)$, so $\mathcal{Z}[\tau, \cdot]$ is well-defined: any two profiles $\mathbf{d}, \mathbf{d}'$ that agree on type-$\tau$ components yield the same $\pi^*(\cdot \mid \tau, \mathbf{d}) = \pi^*(\cdot \mid \tau, \mathbf{d}')$. Substituting into Equation~\ref{eq:Ui} reduces provider $i$'s interim expected utility to a finite sum over $\mathcal{S}$ of cached probabilities times closed-form revenue and cost terms:
\[
    U_i(\mathbf{d}_i, \sigma_{-i}; c_i)
    = \E_{c_{-i}, \tau} \sum_{S \in \mathcal{S}} \mathcal{Z}\bigl[\tau, d_i^\tau, \sigma_{-i}^\tau(c_{-i})\bigr](S) \cdot \bigl[ d_i^\tau F_i(S) - c_i \mathrm{tok}_i(S) \bigr].
\]
Each evaluation is therefore $O(|\Scal|)$ once the cache is loaded. The full procedure is detailed in Algorithm~\ref{alg:bne}.
\end{proof}

\subsection{Algorithm~\ref{alg:bne}: iterated best response over cached customer policies}
\label{app:alg1}

\begin{algorithm}[t]
\caption{Previous-sweep IBR over cached routing policies}
\label{alg:bne}
\begin{algorithmic}[1]
\Require Cache $\mathcal Z$, finite cost/bid grids, prior $F$, maximum sweeps $R$
\State Initialize $\sigma_i^{(0)}(c)=(d_{\max},\ldots,d_{\max})$ for all $i,c$
\For{$r=1,\ldots,R$}
  \For{each supplier $i$ and cost grid point $c$}
    \For{each candidate $\mathbf d\in D_d^K$}
      \State Evaluate $u(\mathbf d)=U_i(\mathbf d,\sigma_{-i}^{(r-1)};c)$ using the cache
      \State Sum over opponent costs with weight $\prod_{j\ne i}F(c_j)$
    \EndFor
    \State Set $\sigma_i^{(r)}(c)$ to a maximizing candidate using fixed tie-breaking
  \EndFor
  \If{the profile is unchanged after the full sweep}
    \State Enumerate every unilateral grid deviation to verify the fixed point
    \State \Return the profile and its deviation residual
  \EndIf
  \State Record repeated profiles and cycle diagnostics
\EndFor
\State \Return the trace and any candidate empirical distributions for separate auditing
\end{algorithmic}
\end{algorithm}

\subsection{Algorithm~\ref{alg:fp}: fictitious play and certification}
\label{app:fp}

Fictitious play~\citep{brown1951fictitious} is run on the same cached finite game as IBR. Each supplier--cost pair $(i,c)$ is an agent of the agent-normal form, whose strategy is a distribution $\mu_i(\cdot\mid c)$ over $D_d^K$. The reported profile is the vector of empirical best-response frequencies after the final round, and it is certified by the deviation residual of Appendix~\ref{app:deviation_audit}. FP is a search procedure: it converges in special classes~\citep{robinson1951iterative} but can cycle in general~\citep{shapley1964topics}, so no claim rests on its convergence.

\begin{algorithm}[t]
\caption{Fictitious play over cached routing policies, with certification}
\label{alg:fp}
\begin{algorithmic}[1]
\Require Cache $\mathcal{Z}$, finite cost and bid grids, prior $F$, number of rounds $R$, and Monte Carlo sample size $S$
\State Initialize $n_i(c,a)\leftarrow 0$ and $\bar{\mu}_i(a\mid c)\leftarrow 1/\lvert D_d^K\rvert$ for every supplier $i$, cost point $c$, and action $a\in D_d^K$
\For{$r=1,\ldots,R$}
    \For{each supplier $i$ and cost grid point $c$, in a fixed sequential order}
        \State Evaluate $u(\mathbf d)=U_i(\mathbf d,\bar{\mu}_{-i};c)$ for each $\mathbf d\in D_d^K$ using exact summation over the rivals' finite cost grids and $S$ Monte Carlo samples from their current empirical action mixtures
        \State $\mathbf d^\star\gets$ a maximizer of $u$ using the fixed lowest-bid tie-breaking rule
        \State $n_i(c,\mathbf d^\star)\gets n_i(c,\mathbf d^\star)+1$
        \State $\bar{\mu}_i(\cdot\mid c)\gets n_i(c,\cdot)\big/\sum_a n_i(c,a)$
    \EndFor
\EndFor
\State Set $\mu_i(\cdot\mid c)\gets\bar{\mu}_i(\cdot\mid c)$ for every supplier $i$ and cost point $c$
\State Enumerate every unilateral grid deviation against $\mu$ and compute $\epsilon(\mu)$
\State \Return $\mu$ together with $\epsilon(\mu)$
\end{algorithmic}
\end{algorithm}

For the reported FP profiles, we use $R=2000$ rounds and $S=100$ Monte Carlo samples per candidate evaluation. Supplier--cost agents are updated sequentially, with no early-stopping rule. Expectations over the finite rival-cost grid are computed exactly, whereas expectations over rivals' empirical action mixtures are estimated by Monte Carlo.

\subsection{Convergence and cycles}
\label{app:cycles}

\begin{remark}[Termination and cycles]
\label{rem:cycles}
After each full sweep, unchanged strategies trigger a fixed-point check against all grid deviations. If an orbit repeats, we record its period and cost-conditional action frequencies as a candidate mixed profile. Neither the last iterate nor a synchronized cycle-phase average is treated as a mixed BNE without an independent evaluation of unilateral deviations. In the learned T1--T3 games, IBR produces cycles; the reported mixed profiles are therefore obtained using Algorithm~\ref{alg:fp}. IBR cycle averages are retained only as solver diagnostics, with their deviation residuals reported in Appendix~\ref{app:revision_audits}.
\end{remark}

\subsection{Implementation and reproducibility}
\label{app:impl}

Our implementation is approximately 800 lines of Python. The customer policy is trained with PyTorch using the Adam optimizer, learning rate $5 \times 10^{-3}$, 25 epochs with 15 mini-batches of 32 queries each, and evaluated over 60 mini-batches. Cache files are persisted as Python pickles and loaded in milliseconds. The complete code, cached customer policies, and configuration files used to produce the figures and tables in this paper are included in the supplementary material.

\subsection{Rational-baseline check}
\label{app:rational_baseline}

The analytical control selects a utility-maximizing mode for each query type and bid profile, breaking ties lexicographically, and supplies its own cache to the same IBR interface. The audit finds zero aggregate participation/token monotonicity violations in 3,024 four-point comparisons and 7,938 finer-grid comparisons. Only 30 of 18,144 active mode cells increase on the four-point grid, all due to within-supplier mode reallocation. Task leaders retain high own-task bids and weaker suppliers discount, but analytical IBR reaches pure fixed points while the learned T1--T3 games cycle. The control supports qualitative pricing, not uniform mode-wise monotonicity or router-independent equilibrium structure. Grid checks do not establish continuous-action continuity.

\section{Synthetic profiles and the two-provider illustration}
\label{app:synthetic}

This appendix gives the synthetic profiles behind Section~\ref{sec:headline}, the full figure for the two-provider illustration (Figure~\ref{fig:headline}), and the two-provider per-type game used as the baseline of the robustness sweeps (Section~\ref{sec:robustness}).

\subsection{Synthetic capability profiles}

\begin{table}[t]
\centering
\caption{Per-type base accuracy $\alpha(\tau)$ for the synthetic two-provider profiles. Bold entries indicate each provider's specialty type.}
\label{tab:profiles}
\begin{tabular}{llccc}
\toprule
\textbf{Setting} & \textbf{Provider} & \textbf{Math} & \textbf{Code} & \textbf{Knowledge} \\
\midrule
\multirow{2}{*}{2-LLM (uniform-discount, per-type)}
  & A & \textbf{0.88} & 0.80          & 0.72          \\
  & B & 0.82          & \textbf{0.85} & \textbf{0.83} \\

\bottomrule
\end{tabular}
\end{table}

All synthetic experiments use $r=1$, $\lambda=35$, $\rho_i=10^{-5}$~USD/token, discount grid $D_d=\{0.8,0.9,1.0,1.1\}$, and the five-point cost grid $\mathcal{C}_d=\{2.0,3.0,4.0,5.0,6.0\}\times10^{-6}$~USD/token, with an i.i.d.\ uniform prior over its points.

\subsection{2-LLM uniform-discount headline (full 3-panel figure)}
\label{app:headline_extra}

We start with the simplest setting: two providers and a single discount factor per provider (no per-type differentiation). Both providers have similar overall capabilities ($\bar\alpha_A = 0.80$, $\bar\alpha_B = 0.83$), with A having a comparative advantage in Math and B in Code and Knowledge.

\begin{figure}[!ht]
\centering

\begin{subfigure}[t]{0.37\linewidth}
    \centering
    \includegraphics[width=\linewidth]{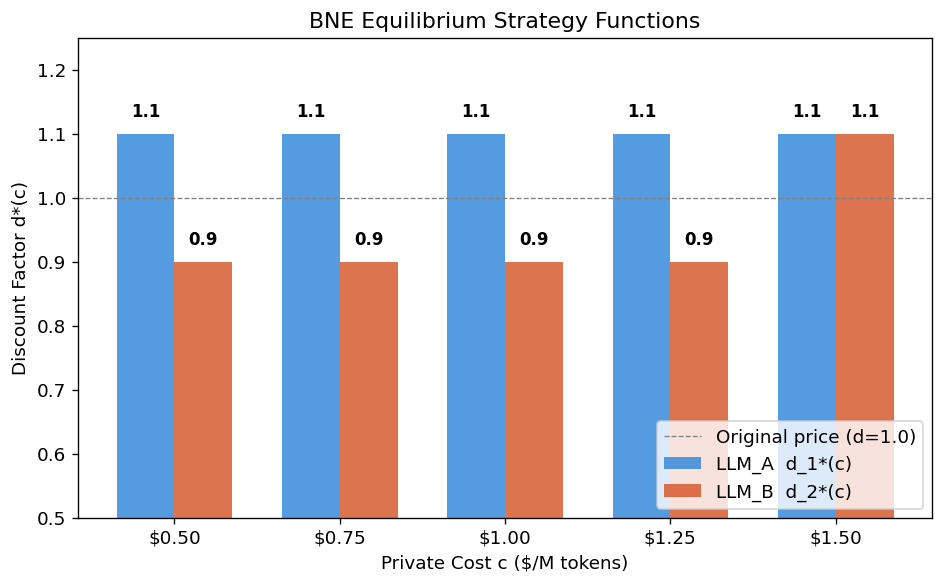}
    \caption{Strategies $d^*_A(c)$ and $d^*_B(c)$.}
    \label{fig:headline_strategies}
\end{subfigure}
\hfill
\begin{subfigure}[t]{0.58\linewidth}
    \centering
    \includegraphics[width=\linewidth]{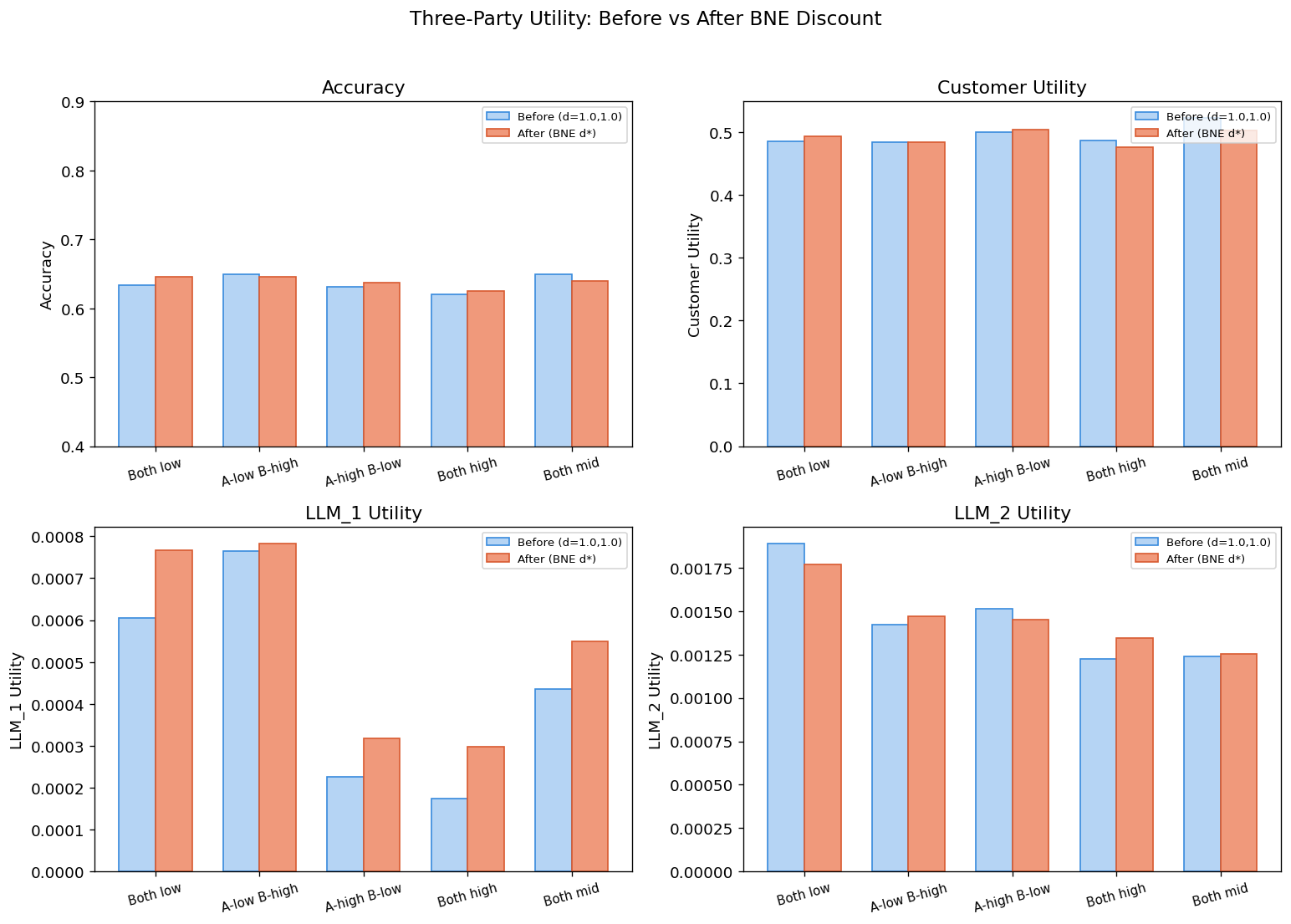}
    \caption{Three-party utility comparison.}
    \label{fig:headline_utility}
\end{subfigure}

\vspace{0.2em}

\begin{subfigure}[t]{0.75\linewidth}
    \centering
    \includegraphics[width=\linewidth]{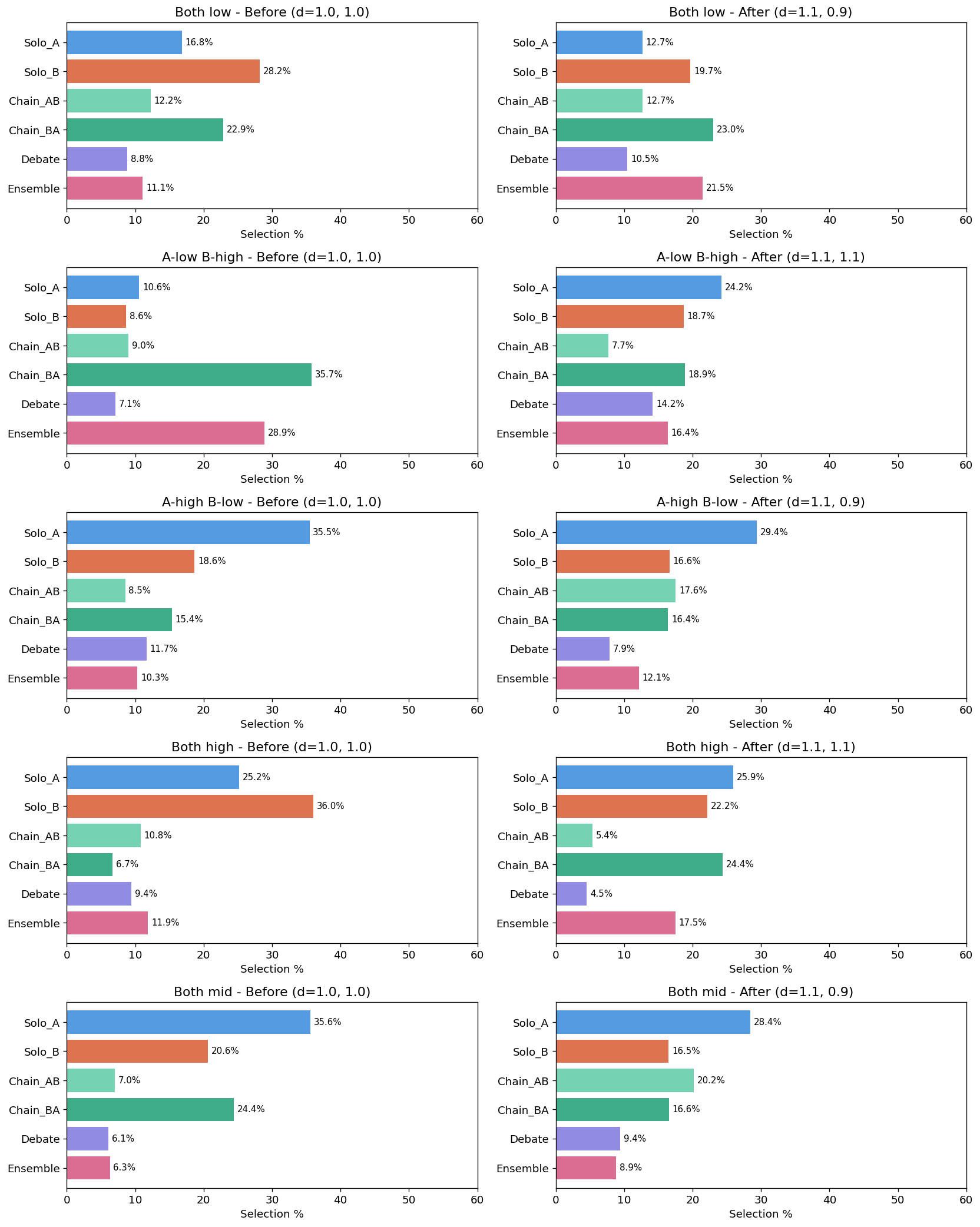}
    \caption{Mode distribution before and after BNE.}
    \label{fig:headline_modes}
\end{subfigure}

\vspace{-0.5em}
\caption{2-LLM uniform-discount game. 
(a) Provider A holds at $d=1.1$; provider B's bid is weakly increasing in its cost.
(b) Despite lower selection probability, A retains a higher per-query margin. 
(c) Mode selection shifts under BNE discounts, with more queries routed through B-favoring modes.}
\label{fig:headline_3panel}
\end{figure}

Figure~\ref{fig:headline_3panel}(a) shows the synthetic strategy profiles: A holds at $d_{\max}=1.1$ at every cost, while B bids $0.9$ at the four lower cost points and $1.1$ at the highest. B's bid is therefore weakly increasing in its private cost, consistent with the direction predicted by Corollary~\ref{cor:price_mono}. This finite-grid example illustrates the resulting strategy pattern rather than verifying the hypotheses of Theorem~\ref{thm:pure}; cost ordering on the calibrated caches is tested directly in Appendix~\ref{app:revision_audits}.

An informal reading: A is selected on Math queries, its strong type, for a wide range of $\mathbf{d}$, so reducing $d_A$ does little to expand its market share and A retains its margin. B faces more elastic demand on its weaker types, where shading can shift selection. Figure~\ref{fig:headline_3panel}(b)--(c) is consistent with this reading: under the computed discounts, the customer routes more queries to B-favoring modes, while A retains a higher per-query margin.

The flat-then-shade pattern observed here motivates two natural questions: Appendix~\ref{app:pertype_extra} lets providers price-discriminate across query types; that per-type game is the baseline of the robustness sweeps in Appendix~\ref{app:robustness}.

\subsection{2-LLM per-type-discount extension}
\label{app:pertype_extra}

We now allow each provider to set a separate discount factor for each of the three query types: Math, Code, and Knowledge. The strategy space per cost realization expands from $|D_d| = 4$ to $|D_d|^K = 64$, but by Lemma~\ref{lem:separability}, the BNE decomposes into three independent per-type subgames.

\begin{figure}[!t]
\centering
\begin{subfigure}[t]{0.75\textwidth}
    \centering
    \includegraphics[width=\linewidth]{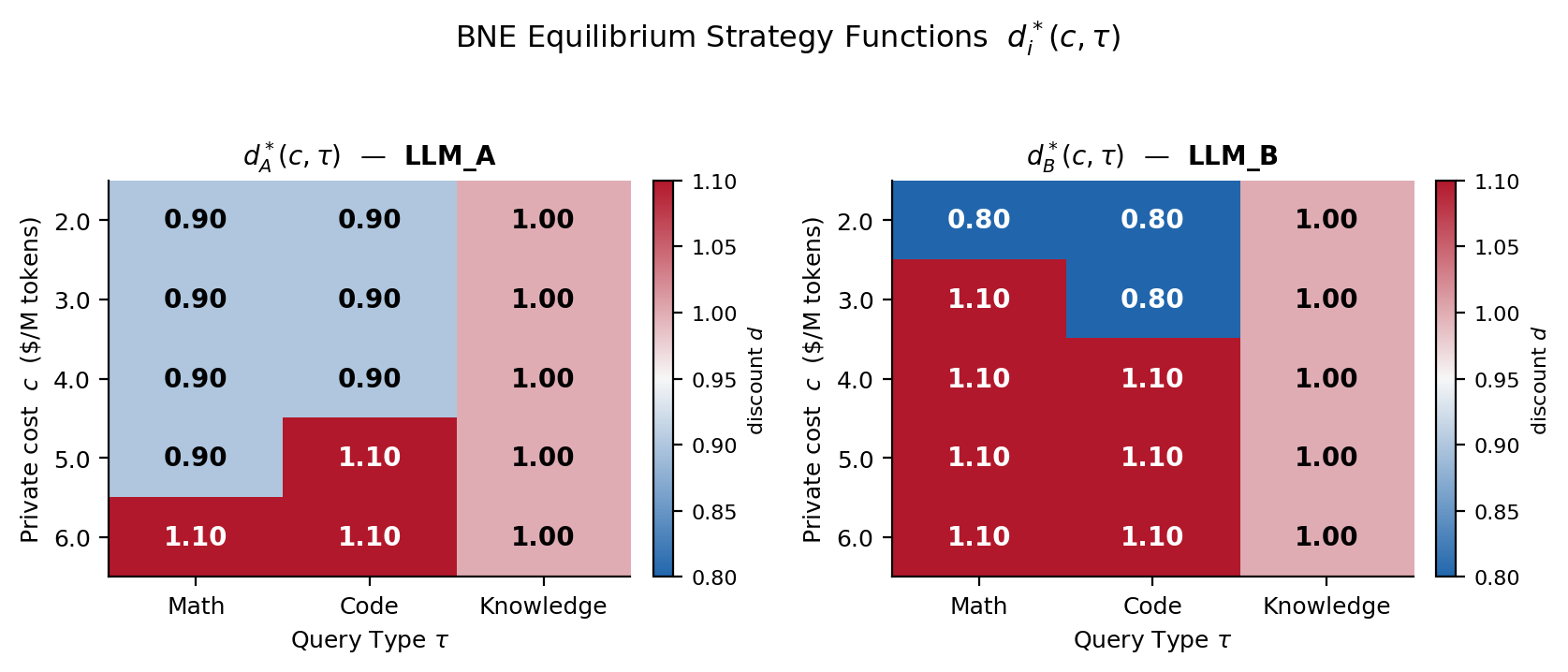}
    \caption{Per-type strategy heatmap $\sigma_i^{\tau*}(c)$.}
    \label{fig:pertype_heatmap}
\end{subfigure}
\vspace{0.25em}
\begin{subfigure}[t]{0.75\textwidth}
    \centering
    \includegraphics[width=\linewidth]{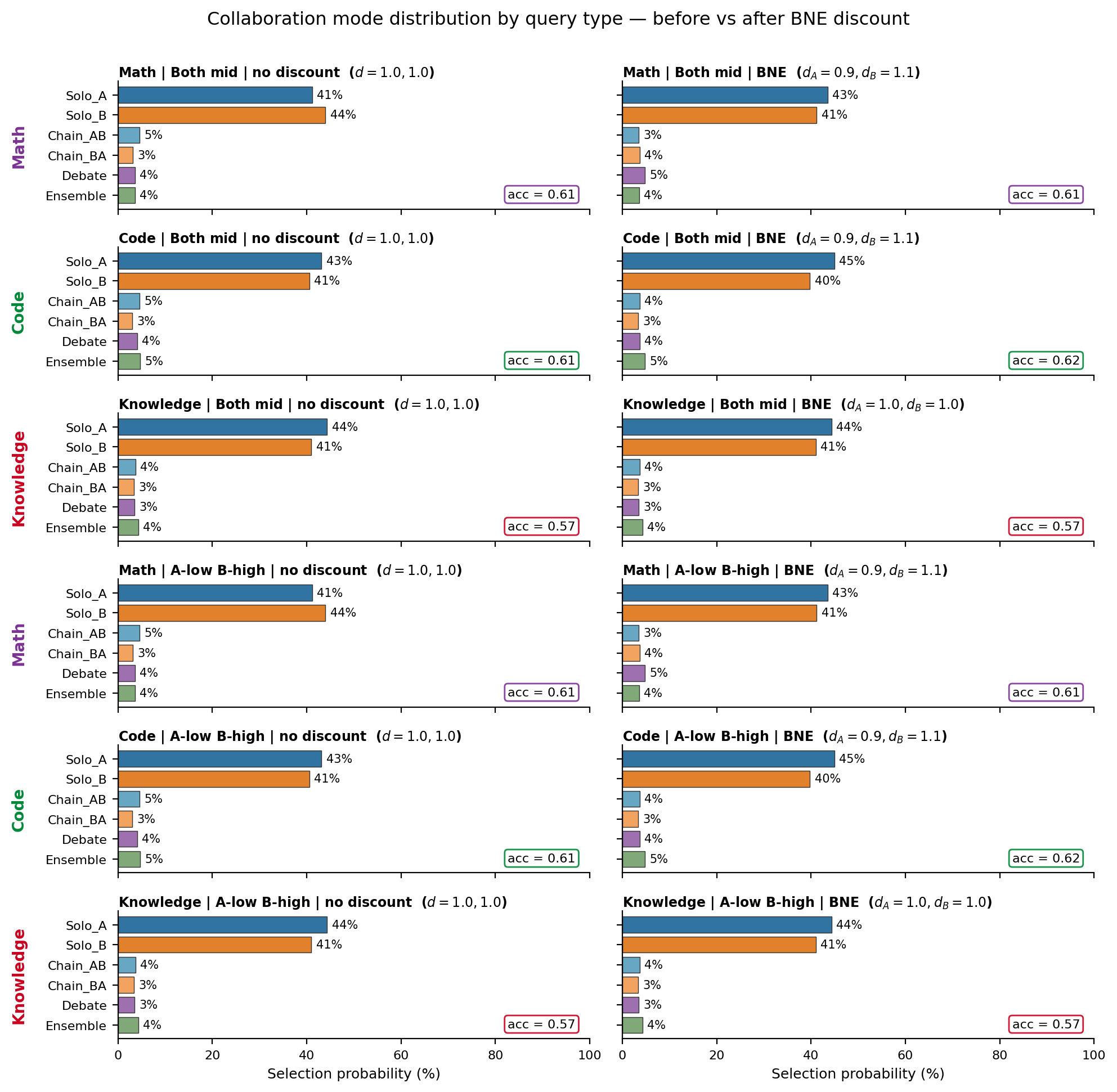}
    \caption{Mode distribution by query type.}
    \label{fig:pertype_modedist}
\end{subfigure}
\vspace{0.25em}
\begin{subfigure}[t]{0.75\textwidth}
    \centering
    \includegraphics[width=\linewidth]{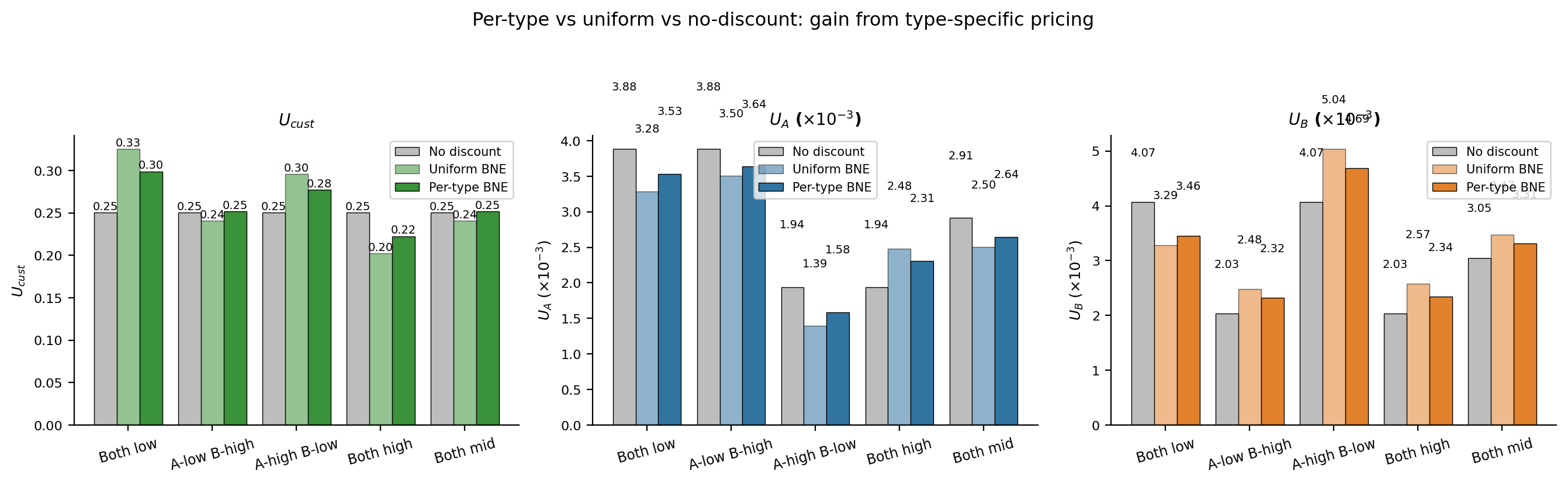}
    \caption{Per-type vs.\ uniform vs.\ no-discount.}
    \label{fig:pertype_utility}
\end{subfigure}
\vspace{-0.3em}
\caption{2-LLM per-type-discount game. (a) Each provider holds at $d_{\max}=1.1$ on its strong type and shades on its weak types: A holds Math, while B holds Code and Knowledge. (b) Math queries flow predominantly through A; Code and Knowledge queries flow through B. (c) Per-type discounting increases each party's utility relative to uniform discounting; the asymmetric structure is preserved.}
\label{fig:pertype}
\end{figure}

Figure~\ref{fig:pertype}(a) displays the equilibrium discount factor $\sigma_i^{\tau*}(c_i)$ as a heatmap over cost and query type for each provider. The structure is striking: each provider holds at $d=1.1$ \emph{uniformly across all costs} on its strong type, with A on Math and B on Code and Knowledge, and shades only on its weak type. In other words, the asymmetric pattern from Appendix~\ref{app:headline_extra} now manifests \emph{per type}: each provider behaves as a ``specialist'' on its fortress queries and as a ``competitor'' on the others.

Two consequences follow. First, market share concentrates by type, as shown in Figure~\ref{fig:pertype}(b): Math queries route predominantly through A-favoring modes, while Code and Knowledge queries route through B-favoring modes. Second, the per-type structure does not weaken provider rent extraction; if anything, the cleaner type separation \emph{amplifies} it relative to a uniform-discount BNE, as shown in Figure~\ref{fig:pertype}(c).

\section{Synthetic robustness sweeps}
\label{app:robustness}

The four synthetic sweeps behind Figure~\ref{fig:robust_summary} vary one parameter at a time around the two-provider per-type game of Appendix~\ref{app:pertype_extra} (profiles in Table~\ref{tab:profiles}; $\lambda=35$ is chosen so that the price term in Equation~\eqref{eq:Ucust} is comparable to a 25--35\% accuracy reduction at typical fees). Table~\ref{tab:sweeps} lists the settings and the reported asymmetry scores (Equation~\eqref{eq:asym_score}) of the computed IBR profiles. The scores are computed from the finite-grid profiles displayed in the corresponding sweep figures. These are descriptive synthetic results, separate from the calibrated audits.

\begin{table}[ht]
\centering
\small
\caption{Synthetic robustness sweeps (16 configurations) and reported asymmetry scores.}
\label{tab:sweeps}
\begin{tabularx}{\linewidth}{@{}l>{\raggedright\arraybackslash}X>{\raggedright\arraybackslash}p{3.6cm}@{}}
\toprule
Sweep & Settings & Asymmetry score\\
\midrule
S1 bid grid & markdown-only $\{0.7,\dots,1.0\}$; baseline $\{0.8,\dots,1.1\}$; finer $\{0.7,\dots,1.2\}$ & $0.06$ (markdown-only), $0.06$ (baseline), $-0.04$ (finer)\\

S2 cost prior & uniform; triangular with midpoint mode; truncated lognormal with the same support and mean & $0.06$ for all three priors\\

S3 query mix & uniform; $0.70$ on Math, Code, or Knowledge, the rest split evenly & $0.06$ for all four query mixes\\

S4 $\lambda$ & $\{15,25,35,50,100,200\}$ & $0.06,\ 0.02,\ 0.00,\ -0.14,\ -0.14,\ 0.00$, respectively\\
\bottomrule
\end{tabularx}
\end{table}

The score is positive in most tested configurations and nonnegative in 13 of 16 configurations. It is unchanged across the tested cost priors and query mixtures, but varies with the bid grid and $\lambda$. In the price-sensitivity sweep, the score decreases from $0.06$ at $\lambda=15$ to $-0.14$ at $\lambda=50$ and $100$, before returning to $0.00$ at $\lambda=200$. These descriptive finite-grid results indicate stronger robustness to the cost prior and query mix than to the bid grid and price-sensitivity parameter; they are not general comparative-static results.

\section{Calibration details}
\label{app:calibration}

This appendix reports the complete output of the calibration pipeline used to construct the calibrated profiles in Section~\ref{sec:calibrated}. We calibrated nine open-weight models drawn from five families and a 3B--32B parameter range, each evaluated on five benchmarks (\textsc{Gsm8k}, \textsc{Math}, \textsc{HumanEval}, \textsc{Mbpp}, \textsc{Mmlu}) at three difficulty bins (easy / medium / hard), with three item-sampling seeds per cell. The accuracy and summary-ability tables report three-seed means, while per-seed values are retained in the calibration file. The BNE solver reads the \texttt{accuracy} field of the aggregated calibration file, which is inherited from seed 3; the three-seed means are stored separately in \texttt{accuracy\_by\_bench}. The reported calibrated-game results therefore use the seed-3 accuracy profile.

The calibration pipeline produced four artifacts that the BNE solver consumes: per-task base abilities (Table~\ref{tab:base_ability}), measured chain-boost values (Table~\ref{tab:chain_boost}), blended per-token costs (the cost column in Table~\ref{tab:base_ability}), and the underlying per-(model, benchmark, difficulty) accuracies (Table~\ref{tab:full_calibration}). We report all four for transparency.

\subsection{Cohort and roles}
\label{app:cohort}

\begin{table}[t]
\centering
\small
\caption{The nine open-weight LLMs calibrated for the supply-side experiments. Trio column lists membership across the nine calibrated trios T1--T9 reported in Section~\ref{sec:calibrated} (main-paper trios T1--T3) and Appendix~\ref{app:cycling_regime} (substitution trio T4 and follow-up cohorts T5--T9). $---$ marks models not in any reported BNE trio.}
\label{tab:cohort}
\begin{tabular}{llrll}
\toprule
\textbf{Model} & \textbf{Family} & \textbf{Params} & \textbf{Role} & \textbf{Trio}  \\
\midrule
Qwen2.5-3B-Instruct & Qwen & 3.0B & generalist & T3,T6,T8   \\
Llama-3.2-3B-Instruct & Llama & 3.2B & generalist & T6   \\
Qwen2.5-Coder-7B-Instruct & Qwen & 7.0B & code-tuned & T1,T2,T4,T5,T9   \\
Qwen2.5-Math-7B-Instruct & Qwen & 7.0B & math-tuned & T1,T2,T5,T7,T8   \\
StarCoder2-7B (base) & StarCoder & 7.0B & code (base) & ---  \\
Llama-3.1-8B-Instruct & Llama & 8.0B & generalist & T1,T3,T4,T7,T9   \\
Gemma-2-9B-IT & Gemma & 9.0B & generalist & T5,T6,T7,T9   \\
Mistral-Small-24B-Instruct & Mistral & 24.0B & generalist & T4  \\
Qwen2.5-32B-Instruct & Qwen & 32.0B & generalist & T2,T3,T8   \\
\bottomrule
\end{tabular}
\end{table}

The cohort spans five families: Qwen2.5~\citep{qwen25}, Llama-3.x~\citep{llama3}, Gemma-2~\citep{gemma2}, Mistral Small~\citep{mistralsmall}, and StarCoder2~\citep{starcoder2}. All are used at released weights. The relevant Mistral release announcement is \emph{Mistral Small 3}, dated January 30, 2025, at \url{https://mistral.ai/news/mistral-small-3/}.

\subsection{Benchmark suite}
\label{app:benchmarks}

We evaluate each model on five widely-used benchmarks chosen to cover the three task categories used in our theoretical model: mathematical reasoning, code synthesis, and broad knowledge. Each benchmark provides ground-truth answers and a deterministic grader.

\begin{itemize}
  \item \textbf{GSM8K}~\citep{cobbe2021gsm8k}: 7{,}473 grade-school math word problems with numerical answers. Grading via exact-match on the extracted final number.
  \item \textbf{MATH}~\citep{hendrycks2021math}: $\sim$5{,}000 competition mathematics problems across seven subject configurations (\texttt{algebra}, \texttt{counting\_and\_probability}, \texttt{geometry}, \texttt{intermediate\_algebra}, \texttt{number\_theory}, \texttt{prealgebra}, \texttt{precalculus}). Grading via symbolic equivalence on the boxed final answer. Difficulty levels 1--5 are reported in the dataset; \footnote{We use the \texttt{EleutherAI/hendrycks\_math} mirror, as the original \texttt{hendrycks/competition\_math} repository was removed from HuggingFace by DMCA takedown in early 2025. The mirror is bit-identical, MIT-licensed, and parquet-formatted.}
  \item \textbf{HumanEval}~\citep{chen2021humaneval}: 164 hand-written Python programming problems with function signatures and test suites. Grading via test-suite execution (\textsc{pass@1}).
  \item \textbf{MBPP}~\citep{austin2021mbpp}: 974 mostly basic Python programming problems with hidden test cases. Grading via test-suite execution.
  \item \textbf{MMLU}~\citep{hendrycks2021mmlu}: 14{,}042 multiple-choice questions across 57 subjects covering STEM, humanities, social sciences, and other fields. Grading via exact-match on the chosen answer letter (A--D).
\end{itemize}

We map benchmarks to the theoretical task categories as follows: GSM8K and MATH constitute the math category; HumanEval and MBPP constitute the code category; MMLU constitutes the knowledge category.

\subsection{Inference settings}
\label{app:inference_settings}

All models are served via vLLM~\citep{kwon2023vllm} at their released BF16 precision; no quantization, distillation, or fine-tuning is applied. StarCoder2-7B is the only base model in the cohort and is served with a minimal pass-through chat template (concatenation of message content without role markers); all other models use their published chat templates.

\subsection{Decoupled grading}
\label{app:grading}

For each (model, problem) pair we extract a candidate answer from the model's response and compare against ground truth. Extraction patterns are benchmark-specific (boxed answer for MATH, the number after ``\#\#\#\#'' (else the last number) for GSM8K, code block for HumanEval/MBPP, single letter for MMLU); the full grading code is released alongside the paper. Calibration and grading are decoupled: model responses are persisted before grading so that grader changes do not require re-inference.

\subsection{Difficulty stratification}
\label{app:difficulty}

Each benchmark is stratified using an item-level difficulty proxy. MATH uses the dataset-provided level, with levels~$\{1,2\}$ assigned to easy, level~$3$ to medium, and levels~$\{4,5\}$ to hard. GSM8K uses the number of calculation annotations in the reference solution, with 1--3, 4--6, and at least 7 annotations defining the three bins. HumanEval uses the number of lines in the canonical solution, with 0--5, 6--12, and at least 13 lines. MBPP uses the number of provided test cases, with 1--2, 3--4, and at least 5 tests. Every MBPP item in the split used here has three tests, so only its medium bin is populated. MMLU uses fixed subject lists for the easy, medium, and hard groups. Within each populated bin, $N=50$ items are drawn for each sampling seed.

\subsection{Two notes on data quality before reading the tables}
\label{app:data_quality}

First, certain model--benchmark pairs produce anomalous accuracy patterns. StarCoder2-7B is a base code model without instruction-tuning; its measured \textsc{HumanEval} accuracy is $0.39$ in the easy bin, while its near-zero \textsc{Gsm8k} and \textsc{Math} scores are treated as anomalous calibration outcomes rather than direct evidence of intrinsic mathematical incapability. Mistral-Small-24B returns zero on both \textsc{HumanEval} and \textsc{Mbpp} and $0.26$ on \textsc{Mmlu}; it appears only in T4, which is used as a descriptive substitution-sensitivity trace. Gemma-2-9B-IT returns zero on \textsc{HumanEval} in all three bins, so its Code ability is based on \textsc{Mbpp} alone; these entries are likewise treated as anomalous calibration outcomes. Gemma-2-9B enters T5--T7 and T9, but not the headline T1--T3 cohorts. 
Second, three cells are zero for every model: \textsc{Mbpp}-easy and \textsc{Mbpp}-hard contain no items, while \textsc{Math}-medium is treated as an anomalous calibration outcome. The two zero-valued cells that enter the base abilities (\textsc{Mbpp}-easy and \textsc{Math}-medium) are retained as $0.0$ in the reported calibration; for example, Qwen2.5-Math-7B's Math ability is $0.68$ with the \textsc{Math}-medium entry and would be $0.90$ without it. Because one zero term enters every model's four-term average, each Math and Code ability equals $3/4$ of the mean of its other three terms. Rankings within each task are unchanged, while the absolute Math and Code levels are lowered relative to Knowledge. We therefore interpret these absolute ability levels cautiously and do not treat the zero-valued cells as evidence of intrinsic model incapability. The main conclusions do not rely on the anomalous StarCoder2, Mistral, or Gemma-2 code entries.

\subsection{Per-task base abilities (BNE-solver input)}
\label{app:base_ability}

\begin{table}[t]
\centering
\small
\caption{Per-task base abilities consumed by the BNE solver. Each entry is the mean of (easy, medium) accuracy over the benchmarks mapping to that task type (\textsc{Gsm8k}, \textsc{Math} for Math; \textsc{HumanEval}, \textsc{Mbpp} for Code; \textsc{Mmlu} for Knowledge), including the zero-valued cells of Appendix~\ref{app:data_quality}, averaged over three calibration seeds. The cost column reports the blended dollar cost per million tokens, computed from each model's published input/output pricing weighted by the input/output token mix observed during calibration. 
Bold marks the per-row leader. 
}
\label{tab:base_ability}
\begin{tabular}{lrrrrr}
\toprule
 & \textbf{Math} & \textbf{Code} & \textbf{Knowledge} & \textbf{cost (\$/M tok)} & \textbf{avg tokens} \\
\midrule
Qwen2.5-3B & 0.63 & 0.40 & \textbf{0.64} & 0.065 & 346 \\
Llama-3.2-3B & 0.51 & 0.32 & \textbf{0.61} & 0.062 & 296 \\
Qwen2.5-Coder-7B & 0.58 & 0.50 & \textbf{0.61} & 0.149 & 340 \\
Qwen2.5-Math-7B & \textbf{0.68} & 0.15 & 0.56 & 0.163 & 624 \\
StarCoder2-7B & 0.05 & \textbf{0.22} & 0.19 & 0.147 & 272 \\
Llama-3.1-8B & 0.61 & 0.34 & \textbf{0.68} & 0.151 & 302 \\
Gemma-2-9B-IT & 0.59 & 0.10 & \textbf{0.68} & 0.160 & 284 \\
Mistral-Small-24B & \textbf{0.66} & 0.00 & 0.26 & 0.509 & 348 \\
Qwen2.5-32B & 0.70 & 0.42 & \textbf{0.81} & 0.797 & 322 \\
\bottomrule
\end{tabular}
\end{table}

\subsection{Chain-boost values (BNE-solver input)}
\label{app:chain_boost}

\begin{table}[t]
\centering
\small
\caption{Chain-boost values measured via the strawman protocol: for each problem in each benchmark, we construct a deliberately-wrong predecessor answer and measure the model's correction rate when prompted to review and re-answer. Used by the simulator's \textsc{AccuracyEngine} to compute the chain-mode probability $P(\mathrm{Chain}_{ij}~\mathrm{correct}) = P_i + (1 - P_i) \cdot \mathrm{boost}_j$. The reported values are estimated from up to 30 items per benchmark sampled across the difficulty bins. 
}
\label{tab:chain_boost}
\begin{tabular}{lrrr}
\toprule
 & \textbf{Math} & \textbf{Code} & \textbf{Knowledge} \\
\midrule
Qwen2.5-3B & 0.71 & 0.33 & 0.63 \\
Llama-3.2-3B & 0.54 & 0.35 & 0.57 \\
Qwen2.5-Coder-7B & 0.75 & 0.71 & 0.63 \\
Qwen2.5-Math-7B & 0.85 & 0.27 & 0.47 \\
StarCoder2-7B  & 0.08 & 0.17 & 0.10 \\
Llama-3.1-8B & 0.70 & 0.35 & 0.43 \\
Gemma-2-9B-IT & 0.69 & 0.18 & 0.70 \\
Mistral-Small-24B  & 0.77 & 0.00 & 0.10 \\
Qwen2.5-32B & 0.78 & 0.55 & 0.80 \\
\bottomrule
\end{tabular}
\end{table}

\subsection{Full per-(model, benchmark, difficulty) accuracy}
\label{app:full_calibration}

\begin{table}[t]
\centering
\scriptsize
\caption{Full per-(model, benchmark, difficulty) accuracy from the calibration. Each value is the mean across three random seeds (1, 2, 3). \textbf{e}/\textbf{m}/\textbf{h} denote easy/medium/hard difficulty. Cells reported as 0.00 are either a uniformly zero outcome under our pipeline or an unpopulated (benchmark, difficulty) partition; \textsc{Mbpp}-easy, \textsc{Mbpp}-hard, and \textsc{Math}-medium read zero for every model; \textsc{Mbpp}-easy and \textsc{Math}-medium enter the base abilities as $0.0$ (Appendix~\ref{app:data_quality}).}
\label{tab:full_calibration}
\resizebox{\linewidth}{!}{
\begin{tabular}{lrrrrrrrrrrrrrrr}
\toprule
& \multicolumn{3}{c}{\textsc{Gsm8k}} 
& \multicolumn{3}{c}{\textsc{Math}} 
& \multicolumn{3}{c}{\textsc{HumanEval}} 
& \multicolumn{3}{c}{\textsc{Mbpp}} 
& \multicolumn{3}{c}{\textsc{Mmlu}} \\
\cmidrule(lr){2-4} 
\cmidrule(lr){5-7} 
\cmidrule(lr){8-10} 
\cmidrule(lr){11-13} 
\cmidrule(lr){14-16}
\textbf{Model} 
& \textbf{e} & \textbf{m} & \textbf{h} 
& \textbf{e} & \textbf{m} & \textbf{h} 
& \textbf{e} & \textbf{m} & \textbf{h} 
& \textbf{e} & \textbf{m} & \textbf{h} 
& \textbf{e} & \textbf{m} & \textbf{h} \\
\midrule
Qwen2.5-3B        & 0.89 & 0.78 & 0.62 & 0.83 & 0.00 & 0.45 & 0.63 & 0.56 & 0.38 & 0.00 & 0.41 & 0.00 & 0.67 & 0.62 & 0.34 \\
Llama-3.2-3B      & 0.86 & 0.68 & 0.60 & 0.49 & 0.00 & 0.13 & 0.56 & 0.42 & 0.39 & 0.00 & 0.28 & 0.00 & 0.68 & 0.54 & 0.39 \\
Qwen2.5-Coder-7B  & 0.83 & 0.69 & 0.54 & 0.79 & 0.00 & 0.41 & 0.59 & 0.71 & 0.57 & 0.00 & 0.69 & 0.00 & 0.63 & 0.59 & 0.37 \\
Qwen2.5-Math-7B   & 0.91 & 0.92 & 0.89 & 0.87 & 0.00 & 0.62 & 0.22 & 0.20 & 0.06 & 0.00 & 0.17 & 0.00 & 0.59 & 0.53 & 0.39 \\
StarCoder2-7B     & 0.11 & 0.06 & 0.01 & 0.03 & 0.00 & 0.01 & 0.39 & 0.37 & 0.15 & 0.00 & 0.11 & 0.00 & 0.20 & 0.19 & 0.19 \\
Llama-3.1-8B      & 0.91 & 0.82 & 0.72 & 0.70 & 0.00 & 0.29 & 0.56 & 0.49 & 0.46 & 0.00 & 0.31 & 0.00 & 0.71 & 0.64 & 0.46 \\
Gemma-2-9B-IT     & 0.89 & 0.80 & 0.70 & 0.67 & 0.00 & 0.22 & 0.00 & 0.00 & 0.00 & 0.00 & 0.40 & 0.00 & 0.76 & 0.60 & 0.46 \\
Mistral-Small-24B & 0.93 & 0.88 & 0.84 & 0.81 & 0.00 & 0.47 & 0.00 & 0.00 & 0.00 & 0.00 & 0.00 & 0.00 & 0.26 & 0.25 & 0.19 \\
Qwen2.5-32B       & 0.97 & 0.94 & 0.90 & 0.89 & 0.00 & 0.65 & 0.40 & 0.57 & 0.56 & 0.00 & 0.69 & 0.00 & 0.87 & 0.75 & 0.77 \\
\bottomrule
\end{tabular}
}
\vspace{0.2em}

\end{table}

\subsection{Implementation notes (calibration pipeline)}
\label{app:cal_impl}

The calibration pipeline runs each (model, benchmark) combination at \texttt{n\_per\_difficulty=50} samples (typical) on a single A100 GPU via \texttt{vLLM} as the inference backend. Total compute for the 9-model calibration was approximately 35 GPU-hours summed over three seeds; per-model time ranged from $\sim$1 hour for 3B-class models to $\sim$6.5 hours for the 32B model. Generation used temperature 0.7 with no per-request generation seed; the three seeds select which items are drawn. The full configuration, including chat templates, grading scripts, and per-bench prompts, is included with the code release.

\subsection{Cost data provenance}
\label{app:cost_data}
The price spread cited in Section~\ref{sec:introduction} is based on representative public provider quotes accessed on April~30, 2026. For Llama-3.3-70B, the listed input-token prices are \$0.23 per million tokens at DeepInfra, \$0.88 at Together AI, and \$0.90 at Fireworks, corresponding to a $3.9\times$ range; the corresponding output-token prices are \$0.40, \$0.88, and \$0.90, corresponding to a $2.25\times$ range (\url{https://www.aipricing.guru/meta-pricing/}). Thus, the $3$--$4\times$ same-model comparison in the Introduction refers to quoted input-token rates. Across model classes, public output-token prices range from small open-weight endpoints near \$0.10--\$0.20 per million tokens to GPT-4o at \$10 and Claude~3.5 Sonnet at \$15 per million tokens, spanning roughly two orders of magnitude; see the OpenAI and Anthropic public pricing pages (\url{https://platform.openai.com/docs/pricing} and \url{https://www.anthropic.com/pricing}).

The per-token cost parameters reported in Table~\ref{tab:base_ability} are based on public pricing tables from three commercial inference providers---Together AI, DeepInfra, and Fireworks---accessed in late April 2026. When multiple provider listings were available for a model, we used the median quoted rate; when an exact listing was unavailable, we used a same-family model of comparable size as a pricing proxy. The resulting input- and output-token rates used in the experiments are recorded explicitly for every model in the released calibration file. We combine these rates using the input/output token mix observed during calibration:
\[
\mathrm{cost}_i =
\frac{
p^{\mathrm{in}}_i t^{\mathrm{in}}_i
+
p^{\mathrm{out}}_i t^{\mathrm{out}}_i
}{
t^{\mathrm{in}}_i+t^{\mathrm{out}}_i
},
\]
where $p^{\mathrm{in}}_i$ and $p^{\mathrm{out}}_i$ are prices per million tokens and $t^{\mathrm{in}}_i$ and $t^{\mathrm{out}}_i$ are the average input and output tokens per query. The BNE solver uses a finite private-cost grid bracketing this blended rate rather than treating the blended rate itself as the supplier's private cost; see Section~\ref{sec:computation}

\section{Follow-up calibrated cohorts (T4--T9)}
\label{app:cycling_regime}

This appendix defines the follow-up cohorts whose IBR residuals are reported in Section~\ref{sec:calibrated} and Appendix~\ref{app:revision_audits}. Under IBR they produce solver traces only: a cycle is not a certificate of a mixed BNE, of the absence of a pure BNE, or of equilibrium multiplicity. No welfare claim in the paper rests on these cohorts.

\subsection{Calibrated trios used in this appendix}

The follow-up runs use trios constructed from the same nine open-weight LLMs as the main calibration. Table~\ref{tab:all_trios} summarizes all calibrated trios. The five trios beyond T1, T2, T3 introduced in this appendix are:

\begin{itemize}
\item \textbf{T5} (specialist + Gemma robustness): Qwen-Math-7B, Qwen-Coder-7B, Gemma-2-9B at $\lambda=35$.
\item \textbf{T6} (capability-symmetric small generalists): Llama-3.2-3B, Qwen-3B, and Gemma-2-9B at $\lambda=35$. Qwen-3B and Gemma-2-9B have identical seed-3 Knowledge ability, 0.69.
\item \textbf{T7} (Knowledge tie probe): Qwen-Math-7B, Gemma-2-9B, and Llama-3.1-8B at $\lambda=35$. Gemma-2-9B and Llama-3.1-8B have seed-3 Knowledge abilities of 0.69 and 0.68, respectively, a gap of 0.01.
\item \textbf{T8} (Code tie probe): Qwen-Math-7B, Qwen-3B, and Qwen-32B at $\lambda=35$. Qwen-3B and Qwen-32B have seed-3 Code abilities of 0.380 and 0.405, respectively, a gap of 0.025.
\item \textbf{T9} (Math-and-Knowledge double-tie probe): Gemma-2-9B, Qwen-Coder-7B, Llama-3.1-8B at $\lambda=35$.
\end{itemize}

\begin{table}[t]
\centering
\footnotesize
\setlength{\tabcolsep}{3pt}
\renewcommand{\arraystretch}{0.92}

\caption{Cohort overview. ``IBR outcome'' reports diagnostic IBR behavior on the learned four-point games and is not an equilibrium certificate. ``Reported'' identifies the numerical object used in this paper: FP-certified profiles for T1--T3, deviation residuals for T5--T8, and descriptive solver traces for T4 and T9.}
\label{tab:all_trios}

\begin{tabularx}{\linewidth}{@{}l
>{\raggedright\arraybackslash}X
>{\raggedright\arraybackslash}p{2.8cm}
>{\raggedright\arraybackslash}p{3.5cm}@{}}
\toprule
\textbf{Trio} & \textbf{Cohort role} & \textbf{IBR outcome} & \textbf{Reported} \\
\midrule
\multicolumn{4}{@{}l}{\emph{Main-paper trios}} \\
\midrule

T1 & Specialist: Qwen-Math, Qwen-Coder, Llama-8B & Cycle, period 10 & FP-certified, Table~\ref{tab:absolute_welfare_audit} \\

T2 & Dominance: Qwen-Math, Qwen-Coder, Qwen-32B & Cycle, period 2 & FP-certified, Table~\ref{tab:absolute_welfare_audit} \\

T3 & Size-ladder: Qwen-3B, Llama-8B, Qwen-32B & Cycle, period 3 & FP-certified, Table~\ref{tab:absolute_welfare_audit} \\
\midrule
\multicolumn{4}{@{}l}{\emph{Substitution sensitivity}} \\
\midrule

T4 & Mistral-24B replaces Qwen-Math in T1 & Recorded trace, not audited & Descriptive trace only \\
\midrule
\multicolumn{4}{@{}l}{\emph{Follow-up probes}} \\
\midrule

T5 & Specialist + Gemma robustness & Cycle, period 2 (audited) & Residual only \\

T6 & Capability-symmetric small generalists & Cycle, period 2 (audited) & Residual only \\

T7 & Knowledge tie probe & Cycle, period 2 (audited) & Residual only \\

T8 & Code tie probe & Cycle, period 4 (audited) & Residual only \\

T9 & Math + Knowledge double-tie probe & Near-stable trace, not audited & Descriptive trace only\\
\bottomrule
\end{tabularx}
\end{table}

Each recorded trace runs IBR for 30 rounds on the four-point grid $D_d=\{0.8,0.9,1.0,1.1\}$ at $\lambda=35$. Two runs are available for each of T5--T8, and one run is available for T4 and T9. The recorded profiles represent individual phases of a cycle, or a near-stable trace in the case of T9, and are used only as solver diagnostics rather than as certified equilibrium profiles. Different traces, including the opposite-sign snapshot welfare values observed in the two T6 runs, do not establish distinct equilibria. Similarly, visually similar traces do not establish equilibrium uniqueness or a common attraction basin. T4 is retained only as a substitution-sensitivity trace and is not used for the paper's reported welfare results.

\section{Additional finite-game audits}
\label{app:revision_audits}
This appendix reports finite-game audits for the learned routing caches. We distinguish descriptive IBR traces, cycle-average diagnostics, and FP-certified profiles. All deviation residuals are computed relative to the specified finite payoff tables and therefore bound neither discretization error nor routing-estimation error. The audited IBR calculations use sequential supplier--cost updates.

\subsection{Own-price allocation monotonicity}
\label{app:monotonicity_audit}
Each adjacent-price comparison fixes all other bids and increases one supplier's bid by one grid step. At the mode-cell level, 8,569 of 18,144 learned-cache cells increase ($47.23\%$), with a maximum probability increase of $0.377$. At the supplier-comparison level, 2,737 of 3,024 comparisons have at least one increasing mode involving that supplier ($90.51\%$). Total participation and expected billable tokens increase in $33.66\%$ and $33.27\%$ of the comparisons, respectively, with a maximum token increase of $302.75$. We do not attribute these aggregate exceptions separately to router-training variation or policy structure. These percentages summarize different events and should not be interpreted as sharing the same denominator

The analytical control has 30 increasing mode cells out of 18,144 ($.17\%$), all reallocations, and zero aggregate participation/token violations in 3,024 comparisons. On the finer grid it again has zero aggregate violations in 7,938 comparisons. The learned cache therefore does not uniformly satisfy Assumption~\ref{ass:monotone_customer}; the analytical grid tests support that condition only on tested comparisons.

\subsection{Mixed-profile deviation checks}
\label{app:deviation_audit}
For a cost-conditional mixed strategy profile $\mu$, write $V_i(a_i,\mu_{-i};c_i)$ for Equation~\eqref{eq:Ui} evaluated by summing over opponent costs and independently drawn opponent actions. A conditional finite-grid deviation gain is
\[
g_i(c_i;\mu):=\max_{a_i\in D_d^K}V_i(a_i,\mu_{-i};c_i)
-\E_{a_i\sim\mu_i(\cdot\mid c_i)}V_i(a_i,\mu_{-i};c_i).
\]
The interim criterion is $\epsilon_{\mathrm{int}}(\mu):=\max_{i,c_i}g_i(c_i;\mu)$. An ex ante criterion is $\epsilon_{\mathrm{ex}}(\mu):=\max_i\sum_{c_i}F(c_i)g_i(c_i;\mu)$; it need not equal the interim criterion. Exact BNE on positive-probability grid types has zero gain at every type. All residuals reported in this paper use the interim criterion $\epsilon_{\mathrm{int}}$, in supplier-utility units per query. Numerical residuals must retain their aggregation convention and payoff normalization when comparing runs.

A cycle supplies a marginal action distribution for each supplier conditional on its cost. Independent mixed play uses the product of supplier distributions, not a shared random cycle phase; the latter can preserve cross-supplier correlation and requires a different equilibrium concept. Within-supplier task components can be represented by their marginals when computing the additive payoff, since no term couples different query types. Cycle detection and time averaging alone are not equilibrium tests.

\begin{table}[ht]
\centering
\caption{Cycle-average finite-grid deviation residuals for the audited IBR runs. These values characterize the specified runs and finite payoff tables, not every recorded solver snapshot.}
\label{tab:cycle_residual_audit}
\begin{tabular}{lrr}
\toprule
Cohort & Audited period & Reported residual\\
\midrule
T5 & 2 & $9.77\times10^{-5}$\\
T6 & 2 & $9.92\times10^{-5}$\\
T7 & 2 & $1.10\times10^{-4}$\\
T8 & 4 & $9.68\times10^{-5}$\\
\bottomrule
\end{tabular}
\end{table}
Across six independently estimated caches for T1 and T7 (one cache for each cohort at seeds 7, 11, and 42) IBR cycle-average deviation gains range from $6.31\times10^{-5}$ to $2.48\times10^{-4}$, whereas FP on the same finite payoff tables yields residuals from $4.47\times10^{-7}$ to $3.53\times10^{-5}$. This same-game comparison motivates the use of FP for the reported profiles. It does not establish convergence of IBR or imply that an IBR cycle is an exact mixed equilibrium.

\subsection{Grid, seed, and private-cost checks}
\begin{table}[ht]
\centering
\caption{Learned T1--T3 grid control. The period columns report diagnostic IBR cycles; the monetary-welfare change compares the FP-certified profile on the seven-point grid with the corresponding profile on the four-point grid.}
\label{tab:grid_audit}
\begin{tabular}{lrrr}
\toprule
Trio & Four-point period & Seven-point period & $W_{\mathrm{mon}}$ change\\
\midrule
T1 & 10 & 30 & $-1.19\%$\\
T2 & 2 & 4 & $-.34\%$\\
T3 & 3 & 4 & $-.57\%$\\
\bottomrule
\end{tabular}
\end{table}
The seven-point set is $\{0.8,0.85,0.9,0.95,1.0,1.05,1.1\}$. The analytical control reaches pure fixed points on both grids and preserves the qualitative price ordering. Across six independently estimated caches for T1 and T7 (one cache for each cohort at seeds 7, 11, and 42) the mean own-price token responses are negative, but the rates of positive token responses remain between $29.40\%$ and $34.49\%$. A negative mean response does not establish pointwise monotonicity.

Private-cost monotonicity is a separate test. Across these six caches, adjacent cost-type comparisons pass all 216 of 216 mean-bid tests and all 216 first-order stochastic-dominance tests. Four changes of the most frequent action occur only at modal ties. This supports cost-policy ordering on the tested grid, not own-price allocation monotonicity or an unrestricted continuous-cost theorem.

\subsection{Absolute welfare and profile comparison}
\begin{table}[ht]
\centering
\scriptsize
\setlength{\tabcolsep}{3pt}
\caption{Absolute welfare per query for the reported T1--T3 profiles. ``Mix'' denotes the FP-certified profile. Entries are rounded, so component sums may differ by one unit in the last decimal. Residuals use the interim finite-grid criterion defined in Appendix~\ref{app:deviation_audit}.}
\label{tab:absolute_welfare_audit}
\begin{tabular}{llrrrrrrr}
\toprule
Trio & Profile & Residual & $CS_{\mathrm{mon}}$ & $U_{\mathrm{cust}}$ & $PS_A$ & $PS_B$ & $PS_C$ & $W_{\mathrm{mon}}$\\
\midrule
T1 & No discount & -- & .588878 & .163829 & .002643 & .003012 & .001846 & .596379\\
 & Mix & $7.44\times10^{-6}$ & .603248 & .151522 & .002823 & .003306 & .002012 & .611389\\
 & Planner & -- & .776912 & .157929 & .001913 & .004191 & .004865 & .787881\\
T2 & No discount & -- & .640743 & .238522 & .001673 & .002073 & .003352 & .647841\\
 & Mix & $4.67\times10^{-7}$ & .662589 & .215091 & .002070 & .002624 & .003573 & .670855\\
 & Planner & -- & .845115 & .226315 & .001920 & .004080 & .004920 & .856035\\
T3 & No discount & -- & .638612 & .200033 & .002072 & .001541 & .004127 & .646352\\
 & Mix & $3.08\times10^{-7}$ & .642173 & .195297 & .001779 & .001472 & .004747 & .650172\\
 & Planner & -- & .788637 & .177226 & .003479 & .001507 & .005904 & .799527\\
\bottomrule
\end{tabular}
\end{table}
For T3, the FP-certified profile has $U_{\mathrm{cust}}=0.195297$ and an interim deviation residual of $3.08\times10^{-7}$. The diagnostic IBR cycle-average profile instead has $U_{\mathrm{cust}}=0.193561$ and a residual of $4.16\times10^{-5}$. Because these values are evaluated under different strategy profiles, the paper uses only the FP-certified value as the reported equilibrium result.

The symmetric-capability experiment is a separate two-supplier counterfactual, not the main three-supplier calibration: the symmetric BNE gives both suppliers the mean capability profile, and the planner chooses a mode maximizing $r\alpha(Q,S)-\sum_i c_i\mathrm{tok}_i(S)$, as in Section~\ref{sec:welfare}. Its reported common-unit accounting is
\[
\begin{array}{lrrr}
 & CS_{\mathrm{mon}} & \sum_iPS_i & W_{\mathrm{mon}}\\
\text{No discount} & .5801 & .0060 & .5861\\
\text{Asymmetric BNE} & .5964 & .0067 & .6031\\
\text{Symmetric-capability BNE} & .5833 & .0066 & .5900\\
\text{Planner} & .7272 & .0149 & .7420
\end{array}
\]

\end{document}